\documentclass[twocolumn]{aastex702}

\usepackage{amsmath,amssymb,amstext}
\usepackage{gensymb}
\usepackage{multirow}
\usepackage{rotating}
\usepackage{graphicx}

\usepackage{colortbl}

\newcommand{\tabcite}[1]{\parbox[t]{2cm}{\raggedright\cite{#1}}}

\graphicspath{{./}{Figures/}}

\shorttitle{Spitzer Phase Curve Study}
\shortauthors{Davenport et al.}

\begin{document}

\title{The Spitzer Hot Jupiter Phase Curve Population in the Context of a Large GCM Grid}

% \title{A Uniform Analysis and GCM Comparisons for the Full Set of Spitzer 3.6 µm and 4.5 µm Phase Curves}

\correspondingauthor{Brian Davenport}

\author[0009-0000-7367-5541]{Brian Davenport}
\affiliation{Department of Astronomy, University of Maryland, College Park, MD 20742, USA}
\email{bdav@umd.edu}

\author[0000-0002-2739-1465]{E. M. May}
\affiliation{Johns Hopkins APL, Laurel, MD 20723, USA}
\email{}

\author[0000-0002-2984-3250]{Thomas D. Kennedy}
\affiliation{Department of Astronomy, University of Michigan, Ann Arbor, MI 48109, USA}
\email{}
\author[0000-0003-3963-9672]{Emily Rauscher}
\affiliation{Department of Astronomy, University of Michigan, Ann Arbor, MI 48109, USA}
\email{}
\author[0000-0002-1337-9051]{Eliza M.-R. Kempton}
\affiliation{Department of Astronomy \& Astrophysics, University of Chicago, Chicago, IL 60637, USA}
\email{}
\author[0000-0002-7352-7941]{Kevin B. Stevenson}
\affiliation{Johns Hopkins APL, Laurel, MD 20723, USA}
\email{}
\author[0000-0003-4733-6532]{Jacob L. Bean}
\affiliation{Department of Astronomy \& Astrophysics, University of Chicago, Chicago, IL 60637, USA}
\email{}
\author[0000-0003-4241-7413]{Megan Weiner Mansfield}
\affiliation{Department of Astronomy, University of Maryland, College Park, MD 20742, USA}
\email{}
\author[0000-0002-6980-052X]{Hayley Beltz}
\affiliation{Department of Physics and Astronomy, University of Kansas, Lawrence, KS 66045, USA}
\affiliation{Department of Astronomy, University of Maryland, College Park, MD 20742, USA}
\email{}

\begin{abstract}
Thermal phase curves serve as a powerful observational tool to characterize the global heat distribution of exoplanets, especially when applied to high signal-to-noise targets like hot Jupiters. Together with predictions from 3D general circulation models, they allow us to extract information on planets' climates from a very simple measurement: flux versus time. However, a number of processes have competing or degenerate effects on a planet's flux, and so leveraging population studies allows us to start disentangling such effects. This is especially the case when we have both large datasets and large model grids together. We perform data reductions of phase curves with the Spitzer Space Telescope for 30 hot Jupiters, and for the first time compare the results with large sets of models across multiple GCMs. We find that the models can broadly describe hot Jupiters without need for including confounding physical processes. However, the additional complexities of real atmospheres serve as a significant challenge to making individual planet comparisons, both when applying large grids and personalized simulations. We show that, although metallicity serves as a key factor for the properties of model phase curves, using measured metallicities from observations does little to improve data-model fits. We also identify specific groups of planets whose phase curve measurables are not replicable by the GCMs regardless of parameter choices, as well as highlight key focus areas for moving forward in an era of increasingly precise phase-resolved observations.

\end{abstract}

\section{Introduction}
Phase curve observations remain the prime method for characterizing the global climate of exoplanets \citep{Parmentier2018}. By obtaining flux at all phases, baselined against the stellar flux during secondary eclipse, we can evaluate in detail how the heat from incident starlight is distributed throughout a planet's atmosphere. With JWST, we can obtain unprecedented precision and spectroscopic resolution for thermal phase curves, especially for high signal-to-noise hot Jupiters, leading to fresh insights on such phenomena as nightside cloud cover \citep{Bell2024}. Yet in the five years since its launch, JWST has observed eight full orbits across only six hot Jupiters, with even fewer published analyses. Physical conclusions drawn from these global observations rely largely on comparison with 3D General Circulation Models (GCMs), but questions still remain regarding how well such models replicate real exoplanet atmospheres. Understanding the parameter space where GCMs perform well, and thus can facilitate robust conclusions, and where we need additional or more complex physics requires a sizable population of planets, both observed and modeled, for comparison.

The Spitzer Space Telescope observed over 50 phase curves of 30 hot Jupiters during its Warm Mission. This represents the largest population of thermal phase curves in existence (TESS and Kepler phase curves, for instance, are contaminated by reflected optical light and thus poorly represent the true heat distribution and dynamics of the atmospheres). The Spitzer data allow us to evaluate how phase curve observables vary with planetary parameters such as equilibrium temperature, orbital (or rotational) period, and radius. Using limited subsets of this population, tentative empirical trends between planet properties and phase curve observations have been found (e.g., \cite{Perez-Becker2013, Komacek2016, Zhang2018, Beatty2019, Keating2020, Bell2021, May2022, Davenport2025}). Yet the two recent studies which have so far considered the full set of Spitzer planets find that clear trends fail to persist across a larger population. \cite{Dang2025} analyzed Spitzer's 4.5 $\micron$ observations, and found no significant first-order relationships between planet parameters and measurements beyond those already fundamentally related (e.g., stellar irradiation with dayside brightness temperature). \cite{Swain2025} considered both 3.6 $\micron$ and 4.5 $\micron$ results, also finding no meaningful trends in two-parameter space. They did, however, identify trends in phase curve amplitude with more complex combinations of parameters (i.e., combining radius, temperature, gravity, and period), noting that these relationships may capture the competing effects of a wide range of physical processes. Overall, both works build upon previous assessments that hot Jupiter dynamics rely on a number of factors that are not easily disentangled in empirical studies. 

Numerical models can, though, predict the thermal properties of planets subject to many different processes at once, motivating the need for additional analysis of the Spitzer phase curve population in direct comparison to theory. In past work, similar studies using comparisons to 1D model grids have proved fruitful. \cite{Mansfield2021} and \cite{Wiser2024}, for instance, compared a set of HST eclipse spectra to grids of 1D radiative-convective-thermochemical equilibrium models to study trends in spectral features with irradiation temperature, as well as to make population-level predictions for composition and heat redistribution efficiency. For phase curves, their global coverage make 3D GCMs a natural model choice for detailed comparison. A number of GCM grids exist in literature (e.g., \cite{Parmentier2021, Roman2021, Roth2024, Kennedy2025}), but their presentations focus on theoretical prediction over comparison to observed populations, or test against limited datasets. Further, none of these grids contain all the potential physics that could impact observations (e.g., clouds, magnetism, and molecular dissociation). There remains a need to compare a large population of phase curve observations to a more complete grid of GCMs to test how well the diversity in our models reflect that of the hot Jupiter population we observe.

In this work, we present a new analysis of Spitzer hot Jupiter phase curves with direct comparison to a large GCM grid, first presented by \cite{Roth2024}. We consider also a set of additional GCMs run with parameters specifically matching the observed sample of planets using version 5.0 of the RM-GCM \citep{RM-GCM}. We discuss relevant observations in Section \ref{sec:observations}, and our methods for data reduction and creating the simulated phase curves from GCMs in Section \ref{sec:phase curves}. Section \ref{sec:trend analysis} details our tests for empirical trends, and \ref{sec:GCM} encompasses our comparisons with GCMs. Section \ref{sec:conclusion} outlines our key findings and considerations for future work.

\begin{table*}[]
\begin{rotatetable*}
\hspace{-4.5cm}
\begin{tabular}{|l|cc|c|l|c|c|c|l|l|}
% \begin{tabular}{|l|cc|c|l|c|c|c|p{2.5cm}|p{3.5cm}|}
\hline
\multicolumn{1}{|c|}{\multirow{2}{*}{\textbf{Planet Name}}} &
  \multicolumn{2}{c|}{\textbf{$\#$ Obs}} &
  \textbf{Prog.} &
  \multicolumn{1}{c|}{\multirow{2}{*}{\textbf{PI}}} &
  \multicolumn{1}{c|}{\textbf{Period}} &
  \multicolumn{1}{c|}{\textbf{T$_{eq}$}} &
  \multicolumn{1}{c|}{\textbf{logg}} &
  \multicolumn{1}{c|}{\multirow{2}{*}{\textbf{Reference}}} &
  \multicolumn{1}{c|}{\multirow{2}{*}{\textbf{Previous Analyses}}} \\
\multicolumn{1}{|c|}{} &
  3.6 &
  4.5 &
  \textbf{ID} &
  \multicolumn{1}{c|}{} &
  \multicolumn{1}{c|}{(Days)} &
  \multicolumn{1}{c|}{K} &
  \multicolumn{1}{c|}{(cm$^2$)} &
  \multicolumn{1}{c|}{} &
  \multicolumn{1}{c|}{(See Caption)} \\ \hline
HD 189733b & \multicolumn{1}{c|}{1} & 1 & 60021 & H. Knutson   & 2.219$\pm$1e-5 & 1209$\pm$11 & 3.340$\pm$.07 & \cite{Addison2019} & \cite{Knutson2012} \\ \hline
\multirow{2}{*}{WASP-43b} &
  \multicolumn{1}{c|}{\multirow{2}{*}{2}} &
  \multirow{2}{*}{1} &
  10169 &
  \multirow{2}{*}{K. Stevenson} &
  \multirow{2}{*}{0.813$\pm$4e-8} &
  \multirow{2}{*}{1427$\pm$9} &
  \multirow{2}{*}{3.671$\pm$.05} &
  \multirow{2}{*}{\cite{Esposito2017}} &
  \multirow{2}{*}{\cite{Stevenson2017}} \\
           & \multicolumn{1}{c|}{}  &   & 11001 &              &       &    &       &  &  \\ \hline
HD 209458b & \multicolumn{1}{c|}{1} & 1 & 60021 & H. Knutson   & 3.525$\pm$4e-7  & 1459$\pm$12 & 2.966$\pm$.02 & \cite{Bonomo2017} &  \cite{Zellem2014} \\ \hline
WASP-14b   & \multicolumn{1}{c|}{1} & 1 & 80073 & H. Knutson   & 2.244$\pm$1e-6  & 1872$\pm$29 & 4.065$\pm$.08 &  \cite{Raetz2015} & \cite{Wong2015} \\ \hline
WASP-18b   & \multicolumn{1}{c|}{1} & 1 & 60185 & P. Maxted    & 0.941$\pm$2e-7  & 2429$^{+77}_{-70}$ & 4.197$\pm$.09 &  \cite{Cortes2020} &  \cite{Maxted2013} \\ \hline
\multirow{2}{*}{WASP-12b} &
  \multicolumn{1}{c|}{\multirow{2}{*}{2}} &
  \multirow{2}{*}{2} &
  70060 &
  P. Machalek &
  \multirow{2}{*}{1.091$\pm$1e-7} &
  \multirow{2}{*}{2592$\pm$57} &
  \multirow{2}{*}{3.022$\pm$.01} &
  \multirow{2}{*}{\cite{Chakrabarty2019}} &
  \multirow{2}{*}{\cite{Bell2019}} \\
           & \multicolumn{1}{c|}{}  &   & 90186 & K. Todorov   &       &   &       &  &  \\ \hline
WASP-19b   & \multicolumn{1}{c|}{1} & 1 & 80073 & H. Knutson   & 0.789$\pm$8e-7 & 2113$\pm$29 & 3.135$\pm$.07 & \cite{Cortes2020}  &   \cite{Wong2016} \\ \hline
HAT-P-7b   & \multicolumn{1}{c|}{1} & 1 & 60021 & H. Knutson   & 2.205$\pm$1e-6 & 2733$\pm$21 & 3.273$\pm$.04 &  \cite{Wong2016} &  \cite{Wong2016} \\ \hline
Qatar-2b   & \multicolumn{1}{c|}{1} & 1 & 13038 & K. Stevenson & 1.337$\pm$1e-7 & 1285$\pm$16 & 3.672$\pm$.04 &  \cite{Mocnik2017} &  \cite{May2022} \\ \hline
WASP-77 Ab & \multicolumn{1}{c|}{1} & 1 & 13038 & K. Stevenson & 1.36$\pm$6e-7 & 1715$^{+26}_{-25}$ & 3.436$\pm$.04 & \cite{Cortes2020} & \cite{Davenport2025} \\ \hline
WASP-76b   & \multicolumn{1}{c|}{2} & 1 & 13038 & K. Stevenson & 1.81$\pm$3e-7 & 2231$^{+37}_{-36}$ & 2.833$\pm$.03 & \cite{Fu2021_W76} &  \cite{May2021} \\ \hline
HAT-P-23b  & \multicolumn{1}{c|}{1} & 1 & 13038 & K. Stevenson & 1.213$\pm$2e-6   & 1951$\pm$30 & 3.534$\pm$.05 & \cite{Bakos2011} &  \cite{Dang2025} \\ \hline
KELT-14b   & \multicolumn{1}{c|}{1} & 1 & 13038 & K. Stevenson & 1.71$\pm$3e-7 & 1970$\pm$50 & 3.020$\pm$.03 & \cite{Turner2016} &  \cite{Dang2025} \\ \hline
WASP-33b   & \multicolumn{1}{c|}{1} & 1 & 80073 & H. Knutson   & 1.22$\pm$1e-6  & 2782$\pm$41 & 3.311$\pm$.04 & \cite{Chakrabarty2019} &  \cite{Zhang2018} \\ \hline
HD 149026b & \multicolumn{1}{c|}{1} & 1 & 60021 & H. Knutson   & 2.876$\pm$1e-6 & 1626$^{+69}_{-37}$ & 3.084$\pm$.05 &  \cite{Bonomo2017} & \cite{Zhang2018} \\ \hline
WASP-52b   & \multicolumn{1}{c|}{2} & 1 & 13038 & K. Stevenson & 1.75$\pm$1e-6 & 1315$\pm$35 & 2.849$\pm$.04 &  \cite{Hebrard2013} & \cite{May2022} \\ \hline
Qatar-1b   & \multicolumn{1}{c|}{1} & 1 & 13038 & K. Stevenson & 1.42$\pm$2e-7 & 1418$^{+28}_{-27}$ & 3.390$\pm$.03 &  \cite{Collins2017} & \cite{Keating2020} \\ \hline
WASP-103b  & \multicolumn{1}{c|}{1} & 1 & 11099 & L. Kreidberg & 0.926$\pm$2e-5 & 2508$^{+75}_{-70}$ & 3.198$\pm$.05 &  \cite{Gillon2014} &  \cite{Kreidberg2018} \\ \hline
WASP-121b  & \multicolumn{1}{c|}{1} & 1 & 13242 & T. Evans     & 1.275$\pm$2e-7 & 2409$\pm$24 & 2.925$\pm$.07 &  \cite{Sing2024} &  \cite{Davenport2025} \\ \hline
WASP-34b   & \multicolumn{1}{c|}{-}  & 1 & 14059 & J. Bean      & 4.318$\pm$5e-6  & 1250$\pm$30 & 3.142$\pm$.08 & \cite{Smalley2011} &  \cite{May2022} \\ \hline
WASP-140b  & \multicolumn{1}{c|}{-}  & 1 & 14059 & J. Bean      & 2.236$\pm$8e-7 & 1320$\pm$40 & 3.464$\pm$.12 &  \cite{Hellier2017} &  \cite{May2022} \\ \hline
WASP-95b   & \multicolumn{1}{c|}{-}  & 1 & 14059 & J. Bean      & 2.185$\pm$1e-6  & 1570$\pm$50 & 3.372$\pm$.01 & \cite{Stassun2017} &  \cite{Swain2025} \\ \hline
TrES-3b    & \multicolumn{1}{c|}{-}  & 1 & 14059 & J. Bean      & 1.306$\pm$7e-7  & 1638$\pm$22 & 3.423$\pm$.04 &  \cite{Sozzetti2009} & \cite{Dang2025} \\ \hline
KELT-7b    & \multicolumn{1}{c|}{-}  & 1 & 14059 & J. Bean      & 2.735$\pm$4e-6  & 2048$\pm$27 & 3.093$\pm$.12 &  \cite{Bieryla2015} &  \cite{Swain2025} \\ \hline
WASP-74b   & \multicolumn{1}{c|}{-}  & 1 & 14059 & J. Bean      & 2.138$\pm$1e-6  & 1910$\pm$40 & 2.984$\pm$.13 & \cite{Stassun2017} &  \cite{Dang2025} \\ \hline
KELT-20b   & \multicolumn{1}{c|}{-}  & 1 & 14059 & J. Bean      & 3.474$\pm$2e-6  & 2262$\pm$73 & 3.441$\pm$.04 & \cite{Lund2017} &  \cite{Dang2025} \\ \hline
KELT-16b   & \multicolumn{1}{c|}{-}  & 1 & 14059 & J. Bean      & 0.969$\pm$2e-6  & 2453$^{+55}_{-47}$ & 3.532$\pm$.07 &  \cite{Oberst2017} &  \cite{Bell2021} \\ \hline
MASCARA-1b & \multicolumn{1}{c|}{-}  & 1 & 14059 & J. Bean      & 2.149$\pm$8e-6   & 2570$^{+50}_{-30}$ & 3.610$\pm$.28 &  \cite{Talens2017} &  \cite{Bell2021} \\ \hline
KELT-9b    & \multicolumn{1}{c|}{-}  & 1 & 14059 & J. Bean      & 1.481$\pm$1e-6  & 4050$\pm$180 & 3.300$\pm$.13 &  \cite{Gaudi2017} & \cite{Mansfield2020} \\ \hline
CoRoT-2b   & \multicolumn{1}{c|}{-}  & 1 & 11073 & N. Cowan     & 1.743$\pm$2e-7  &  1535$\pm$21 & 3.61$\pm$.06  &  \cite{Ozturk2019}    & \cite{Dang2018} \\ \hline
\end{tabular}
\caption{Hot Jupiters for which Spitzer observed one or more phase curves, to include program information, previous analyses, and key planet parameters which we use in this work for our trend analyses.} Additional phase curves were also reanalyzed by \citep{Bell2021} and \cite{May2022}, and the entire population was reanalyzed at 4.5 $\mu$m by \cite{Dang2025} and at both 3.6 and 4.5 $\mu$m by \cite{Swain2025}
\label{tab:observations}
\end{rotatetable*}
\end{table*}

\section{Observations}  \label{sec:observations}
From the end of its cryogenic cooling period in 2009 until its 2020 decommissioning, Spitzer conducted its Warm Mission with two photometric channels at 3.6 $\mu$m and 4.5 $\mu$m. During this time, Spitzer observed 53 phase curves of 30 hot Jupiters. An overview of the planets observed is provided in Table \ref{tab:observations}, along with the key planet parameters from the literature employed in our population study. Details on dates, lengths of observations, and additional background are available in the references cited for previous analyses, as well as through the Program IDs provided.

\section{Creating Phase Curves}
\label{sec:phase curves}

\subsection{Data Reduction}
\label{sec:data reduction}
In order to conduct a population study based on results from a uniform data analysis method, each phase curve is analyzed using the Photometry for Orbits, Eclipses, and Transits (\texttt{POET}; \cite{Campo2011}; \cite{Stevenson2012}; \cite{Cubillos2013}) data reduction pipeline\footnote{\textbf{https://github.com/kevin218/POET}}. As shown by \cite{Lust2014}, the centroiding method is important for Spitzer observations, with 2D Gaussian centroiding and center of light centroiding resulting in significant differences in measured centroids, which in turn impacts the intrapixel correction (discussed below). For this reason, it is important that a uniform data analysis uses consistent centroiding methods. %\cite{Lust2014} further found that center of light fitting performs worse than other methods (although \cite{Ingalls2020} finds the opposite). 
POET employs 2D Gaussian centroiding to fit the shape and location of the stellar point response function (PRF). We use a fixed circular aperture, optimized across a range of radii (in pixels) to achieve the best signal-difference-to-noise ratio (SDNR). \texttt{POET} uses a technique known as BiLinearly Interpolated Subpixel Sensitivity (BLISS) mapping to account for Spitzer's major systematic, intrapixel flux variations that lower the indicated flux as the centroid moves around a single pixel \citep{Stevenson2012}. At 4.5 $\micron$, this sensitivity has been mapped in detail for the central region of a single pixel, called the ``sweet spot'', using a calibration star \citep{Ingalls2012, May2020}. The map presented in \cite{May2020} allows for the removal of this intrapixel effect prior to fitting the astrophysical signal, helping to disentangle the degeneracies between the two. However, \cite{May2020} found variability in the calibration observation at 3.6 $\micron$, which \cite{Davenport2025} confirmed to be likely due to variability in the stellar source used for calibration, so no such map exists for this channel. This, along with the fact that many 4.5 $\micron$ observations fall outside of the region for which the fixed sensitivity map was built, or behave oddly relative to the fixed map, means that the fixed map is only used for four of the phase curves.

For the remaining phase curves, we employ standard BLISS mapping, in addition to fitting for a function of the Gaussian full-width half-maximum of the point response function \citep[PRF-FWHM, e.g.][]{Knutson2012, Lewis2013, Lanotte2014,Demory2016a,Demory2016b,Gillon2017,Mendonca2018, May2022} as it moves throughout the observation. PRF detrending corrects for a second-order systematic that results in the shape of the PRF stretching from a circle if the centroid falls at the center of a pixel to an oval if the centroid falls at the edge of a pixel. The primary axis of the oval depends on if the centroid moves towards the top or side of the pixel.

At the light curve fitting stage, we model the phase curve as either as single sinusoid with a period matching the orbital period of the planet or a double sinusoid with an additional component at half the orbital period. Although spherical harmonics or higher-order sinusoids will likely prove to more closely represent true phase curve shapes, which we see through early JWST results, (e.g., \cite{Mikal-Evans2023}, \cite{Bell2024}), we find that with the lower signal-to-noise of Spitzer, most observations are best fit by single sinusoids. The only planet for which spherical harmonics are well-suited is WASP-43\,b, for which \cite{May2020} were able to employ the fixed BLISS map to reduce uncertainties from systematics. The two key observables that we calculate from our fitted phase curves are the amplitude and the offset. The phase curve amplitude we define as a measure of the fractional difference in flux between the hottest and coldest phase of each planet (F$_{max}$-F$_{min}$)/F$_{max}$). The offset is the difference in longitudinal phase (in degrees; eastward is positive by convention) between the planet's hottest point and the sub-stellar point. 

For the transits and eclipses, \texttt{POET} allows for modeling with \cite{Mandel2002}, \texttt{BATMAN} \citep{Kreidberg2015}, and \texttt{SPIDERMAN} \citep{Louden2018}. Additionally, Spitzer's Infrared Array Camera (IRAC), as is typical of many infrared detectors, frequently exhibits flux ramps early during time series observations, which we fit with either linear, quadratic, or exponential functions (or a combination). The optimization and fitting choices made for each reduction are outlined in Table \ref{tab:datareduction}, and are selected by comparing the Bayesian Information Criterion (BIC) of any combination of astrophysical, systematic, and temporal ramp models.

Observations that have previously been published using BLISS mapping with \texttt{POET} are not re-analyzed, and instead we use the previously reported results. These include: WASP-76\,b \citep{May2021},  Qatar-1\,b, Qatar-2\,b, WASP-52\,b, WASP-34\,b, and WASP-140\,b \citep{May2022}, WASP-103\,b \citep{Kreidberg2018}, KELT-9\,b \citep{Mansfield2020}, WASP-77A\,b, and WASP-121\,b \citep{Davenport2025}. We newly reduce the remaining observations with \texttt{POET} for this work. We do not report results for the 3.6 $\micron$ observations of HD 209458\,b, WASP-18\,b, KELT-14\,b, or HD 149026\,b, as the data are too poor to fit. While there also exist 3.6 and 4.5 $\micron$ phase curve observations of HAT-P-2\,b, we do not attempt to analyze these, as this planet is both highly eccentric and variable \citep{deWit2017,Jacobs2025}. The choices made to optimize fits in \texttt{POET} for each phase curve are reported in Table \ref{tab:datareduction}.

\begin{table*}[]
\hspace{-3.7cm}
\begin{tabular}{|l|cc|cc|cc|cc|cc|}
\hline
\multicolumn{1}{|c|}{\multirow{2}{*}{\textbf{Planet Name}}} & \multicolumn{2}{c|}{\textbf{Aperture}} & \multicolumn{2}{c|}{\textbf{Ramp}} & \multicolumn{2}{c|}{\textbf{PRF Order}} & \multicolumn{2}{c|}{\textbf{Phase Function}} & \multicolumn{2}{c|}{\textbf{Notes}} \\
\multicolumn{1}{|c|}{} & 3.6 & 4.5 & 3.6 & 4.5 & 3.6 & 4.5 & 3.6 & 4.5 & 3.6 & 4.5 \\ \hline
HD 189733b$^*$ & \multicolumn{1}{c|}{3.0} & 2.5 & \multicolumn{1}{c|}{Linear} & Linear & \multicolumn{1}{c|}{2nd} & 2nd & \multicolumn{1}{c|}{Symm} & Symm & \multicolumn{1}{c|}{} &  \\ \hline
\multirow{2}{*}{WASP-43b$^*$} & \multicolumn{1}{c|}{2.5} & \multirow{2}{*}{2.0} & \multicolumn{1}{c|}{None} & \multirow{2}{*}{Linear} & \multicolumn{1}{c|}{None} & \multirow{2}{*}{None} & \multicolumn{1}{c|}{Symm} & \multirow{2}{*}{Symm} & \multicolumn{1}{c|}{\multirow{2}{*}{\cite{Stevenson2017}}} & \multirow{2}{*}{\cite{May2020}} \\
 & \multicolumn{1}{c|}{3.0} &  & \multicolumn{1}{c|}{Linear} &  & \multicolumn{1}{c|}{None} &  & \multicolumn{1}{c|}{Asymm} &  & \multicolumn{1}{c|}{} &  \\ \hline
HD 209458b$^*$ & \multicolumn{1}{c|}{-} & 2.25 & \multicolumn{1}{c|}{-} & None & \multicolumn{1}{c|}{-} & 2nd & \multicolumn{1}{c|}{-} & Symm & \multicolumn{1}{c|}{No good fit} &  \\ \hline
WASP-14b & \multicolumn{1}{c|}{3.0} & 3.0 & \multicolumn{1}{c|}{Quad} & Linear & \multicolumn{1}{c|}{3rd} & 2nd & \multicolumn{1}{c|}{Symm} & Symm & \multicolumn{1}{c|}{} &  \\ \hline
WASP-18b & \multicolumn{1}{c|}{-} & 2.25 & \multicolumn{1}{c|}{-} & Lin+Exp & \multicolumn{1}{c|}{-} & 2nd & \multicolumn{1}{c|}{-} & Symm & \multicolumn{1}{c|}{No good fit} &  \\ \hline
\multirow{2}{*}{WASP-12b} & \multicolumn{1}{c|}{\multirow{2}{*}{2.25}} & 2.25 & \multicolumn{1}{c|}{\multirow{2}{*}{Linear}} & None & \multicolumn{1}{c|}{\multirow{2}{*}{1st}} & 1st & \multicolumn{1}{c|}{\multirow{2}{*}{Symm}} & Asymm & \multicolumn{1}{c|}{Ramp for each AOR} & $\Delta BIC$ 198\\
 & \multicolumn{1}{c|}{} & 2.25 & \multicolumn{1}{c|}{} & None & \multicolumn{1}{c|}{} & 2nd & \multicolumn{1}{c|}{} & Asymm & \multicolumn{1}{c|}{$\Delta BIC$ 10} & $\Delta BIC$ 189\\ \hline
WASP-19b & \multicolumn{1}{c|}{2.0} & 2.25 & \multicolumn{1}{c|}{Exp} & Exp & \multicolumn{1}{c|}{1st} & 1st & \multicolumn{1}{c|}{Symm} & Symm & \multicolumn{1}{c|}{} &  \\ \hline
HAT-P-7b & \multicolumn{1}{c|}{2.5} & 2.5 & \multicolumn{1}{c|}{Lin+Exp} & Linear & \multicolumn{1}{c|}{3rd} & 2nd & \multicolumn{1}{c|}{Asymm} & Symm & \multicolumn{1}{c|}{} &  \\ \hline
Qatar-2b$^*$ & \multicolumn{1}{c|}{2.0} & 2.25 & \multicolumn{1}{c|}{Quad} & Quad & \multicolumn{1}{c|}{2nd} & 2nd & \multicolumn{1}{c|}{Symm} & Symm & \multicolumn{1}{c|}{\cite{May2022}} & \cite{May2022} \\ \hline
WASP-77 Ab$^*$ & \multicolumn{1}{c|}{3.5} & 4.5 & \multicolumn{1}{c|}{Lin+Exp} & None & \multicolumn{1}{c|}{3rd} & 1st & \multicolumn{1}{c|}{Asymm} & Symm & \multicolumn{1}{c|}{\cite{Davenport2025}} & \cite{Davenport2025} \\ \hline

% WASP-76b & \multicolumn{1}{c|}{2.25} & 3.0 & \multicolumn{1}{c|}{Lin+Quad} & Linear & \multicolumn{1}{c|}{2nd} & None & \multicolumn{1}{c|}{Symm} & Symm & \multicolumn{1}{c|}{\cite{May2021}} & \cite{May2021} \\ \hline

\multirow{2}{*}{WASP-76b$^*$} & \multicolumn{1}{c|}{2.25} & \multirow{2}{*}{3.0} & \multicolumn{1}{c|}{Linear} & \multirow{2}{*}{Linear} & \multicolumn{1}{c|}{2nd} & \multirow{2}{*}{None} & \multicolumn{1}{c|}{Symm} & \multirow{2}{*}{Symm} & \multicolumn{1}{c|}{\multirow{2}{*}{\cite{May2021}}} & \multirow{2}{*}{\cite{May2021}} \\
 & \multicolumn{1}{c|}{2.25} &  & \multicolumn{1}{c|}{Quad} &  & \multicolumn{1}{c|}{2nd} &  & \multicolumn{1}{c|}{Symm} &  & \multicolumn{1}{c|}{} &  \\ \hline

HAT-P-23b & \multicolumn{1}{c|}{2.0} & 4.0 & \multicolumn{1}{c|}{Linear} & Exp & \multicolumn{1}{c|}{2nd} & 1st & \multicolumn{1}{c|}{Symm} & Symm & \multicolumn{1}{c|}{Excl. y\textgreater{}15.0; $\Delta BIC$ 62} & $\Delta BIC$ 17\\ \hline
KELT-14b$^*$ & \multicolumn{1}{c|}{-} & 2.5 & \multicolumn{1}{c|}{-} & None & \multicolumn{1}{c|}{-} & None & \multicolumn{1}{c|}{-} & Symm & \multicolumn{1}{c|}{No good fit} & $\Delta BIC$ 11\\ \hline
WASP-33b & \multicolumn{1}{c|}{3.0} & 2.5 & \multicolumn{1}{c|}{Exp} & Exp & \multicolumn{1}{c|}{3rd} & 3rd & \multicolumn{1}{c|}{Symm} & Symm & \multicolumn{1}{c|}{$\Delta BIC$ 108} & $\Delta BIC$ 110 \\ \hline
HD 149026b$^*$ & \multicolumn{1}{c|}{-} & 2.75 & \multicolumn{1}{c|}{-} & None & \multicolumn{1}{c|}{-} & 3rd & \multicolumn{1}{c|}{-} & Symm & \multicolumn{1}{c|}{No good fit} &  \\ \hline
\multirow{2}{*}{WASP-52b$^*$} & \multicolumn{1}{c|}{2.25} & \multirow{2}{*}{2.25} & \multicolumn{1}{c|}{Linear} & \multirow{2}{*}{None} & \multicolumn{1}{c|}{2nd} & \multirow{2}{*}{2nd} & \multicolumn{1}{c|}{Symm} & \multirow{2}{*}{Symm} & \multicolumn{1}{c|}{\multirow{2}{*}{\cite{May2022}}} & \multirow{2}{*}{\cite{May2022}} \\
 & \multicolumn{1}{c|}{2.25} &  & \multicolumn{1}{c|}{Linear} &  & \multicolumn{1}{c|}{2nd} &  & \multicolumn{1}{c|}{Symm} &  & \multicolumn{1}{c|}{} &  \\ \hline
Qatar-1b$^*$ & \multicolumn{1}{c|}{-} & 2.25 & \multicolumn{1}{c|}{-} & Quad & \multicolumn{1}{c|}{-} & None & \multicolumn{1}{c|}{-} & Symm & \multicolumn{1}{c|}{} & \cite{May2022} \\ \hline
WASP-103b & \multicolumn{1}{c|}{2.75} & 2.75 & \multicolumn{1}{c|}{Linar} & Linear & \multicolumn{1}{c|}{None} & None & \multicolumn{1}{c|}{Symm} & Symm & \multicolumn{1}{c|}{\cite{Kreidberg2018}} & \cite{Kreidberg2018} \\ \hline
WASP-121b$^*$ & \multicolumn{1}{c|}{2.5} & 2.5 & \multicolumn{1}{c|}{Exp} & None & \multicolumn{1}{c|}{3rd} & 2nd & \multicolumn{1}{c|}{Symm} & Symm & \multicolumn{1}{c|}{\cite{Davenport2025}} & \cite{Davenport2025} \\ \hline
WASP-34b$^*$ & \multicolumn{1}{c|}{-} & 2.75 & \multicolumn{1}{c|}{-} & None & \multicolumn{1}{c|}{-} & None & \multicolumn{1}{c|}{-} & Symm & \multicolumn{1}{c|}{} & \cite{May2022} \\ \hline
WASP-140b$^*$ & \multicolumn{1}{c|}{-} & 2.5 & \multicolumn{1}{c|}{-} & None & \multicolumn{1}{c|}{-} &None  & \multicolumn{1}{c|}-{} & Asymm & \multicolumn{1}{c|}{} & \cite{May2022} \\ \hline
WASP-95b$^*$ & \multicolumn{1}{c|}{-} & 3.0 & \multicolumn{1}{c|}{-} & None & \multicolumn{1}{c|}{-} & 1st & \multicolumn{1}{c|}{-} & Symm & \multicolumn{1}{c|}{} & Excl. x\textgreater{}14.5; $\Delta BIC$ 21 \\ \hline
TrES-3b$^*$ & \multicolumn{1}{c|}{-} & 2.25 & \multicolumn{1}{c|}{-} & None & \multicolumn{1}{c|}{-} & 2nd & \multicolumn{1}{c|}{-} & Symm & \multicolumn{1}{c|}{} & Excl. x\textgreater{}15.3; $\Delta BIC$ 18 \\ \hline
KELT-7b & \multicolumn{1}{c|}{-} & 5.0 & \multicolumn{1}{c|}{-} & None & \multicolumn{1}{c|}{-} & 2nd & \multicolumn{1}{c|}{-} & Symm & \multicolumn{1}{c|}{} & Excl. x\textgreater{}15.5; $\Delta BIC$ 11 \\ \hline
WASP-74b$^*$ & \multicolumn{1}{c|}{-} & 4.5 & \multicolumn{1}{c|}{-} & Linear & \multicolumn{1}{c|}{-} & 2nd & \multicolumn{1}{c|}{-} & Symm & \multicolumn{1}{c|}{} & Excl. x\textgreater{}15.2; $\Delta BIC$ 39 \\ \hline
KELT-20b & \multicolumn{1}{c|}{-} & 2.5 & \multicolumn{1}{c|}{-} & None & \multicolumn{1}{c|}{-} & 2nd & \multicolumn{1}{c|}{-} & Symm & \multicolumn{1}{c|}{} & $\Delta BIC$ 1 \\ \hline
KELT-16b & \multicolumn{1}{c|}{-} & 2.25 & \multicolumn{1}{c|}{-} & None & \multicolumn{1}{c|}{-} & 3rd & \multicolumn{1}{c|}{-} & Symm & \multicolumn{1}{c|}{} &  \\ \hline
MASCARA-1b & \multicolumn{1}{c|}{-} & 4.0 & \multicolumn{1}{c|}{-} & None & \multicolumn{1}{c|}{-} & 2nd & \multicolumn{1}{c|}{-} & Symm & \multicolumn{1}{c|}{} &$\Delta BIC$ 14 \\ \hline
KELT-9b & \multicolumn{1}{c|}{-} & 2.5 & \multicolumn{1}{c|}{-} & Linear & \multicolumn{1}{c|}{-} & 1st & \multicolumn{1}{c|}{-} & Asymm & \multicolumn{1}{c|}{} & \cite{Mansfield2020} \\ \hline
CoRoT-2b & \multicolumn{1}{c|}{-} & 4.5 & \multicolumn{1}{c|}{-} & Linear & \multicolumn{1}{c|}{-} & 2nd & \multicolumn{1}{c|}{-} & Asymm & \multicolumn{1}{c|}{} & $\Delta BIC$ 18 \\ \hline
\end{tabular}
\caption{Key optimization and fitting choices made in \texttt{POET}, which are discussed in more detail in Section \ref{sec:data reduction}. For previous results, the values are derived from the publications listed in the Notes columns. Otherwise, analyses were newly completed for this work. When notes state that x or y pixels are excluded, these refer to instances where pointing drifted during the observation. For phase curves newly analyzed in this work, $\Delta BIC$ to the next most preferred model is shown in the notes. Results with  $\Delta BIC \geq 10$ are chosen except when the simplest model (no ramp, symmetric phase function) is preferred.
\\
 $^*$Planet modeled using RM-GCM (see Section \ref{subsubsec: RM-GCM})}
\label{tab:datareduction}
\end{table*}

\subsection{General Circulation Models}
\label{sec:GCM}
In order to compare the data against models, we calculate phase curve amplitudes and offsets from simulated phase curves generated from a grid of GCMs by \cite{Roth2024} (hereafter, the Roth Grid) as well as from individual-planet runs using the RM-GCM \citep{Rauscher2010, Rauscher2012, Malsky2024}.

\subsubsection{Roth GCM grid}
\cite{Roth2024} generate model phase curves in both the Spitzer 3.6 $\micron$ and 4.5 $\micron$ bandpasses by post-processing SPARC/MIT GCM runs across a wide parameter space. These represent a grid spanning a range of: equilibrium temperatures ($T_{eq}$ = 1000-2400 K), metallicities ([M/H] = 0.0, 0.7, 1.5), stellar types (M$_{star}$ = 0.8 , 1.1, 1.5 M$_{\odot}$; these values are used in combination with $T_{eq}$ to approximate orbital period), surface gravities (log(g [m/s$^2$]) = 0.8, 1.3, 1.8), and drag timescales (log($\tau_{drag}$ [s]) = 0, 3, 4, 5), each run both with and without the representative optical absorbers TiO and VO (for $T_{eq}\geq1400$ K), for a total of 345 GCMs. They post-process using the \cite{Marley1999} radiative transfer code, applying a correlated-\textit{k} distribution for opacities, across $\sim$200 wavelength bins from 0.2-227 $\micron$, subsets of which are used to overlap with Spitzer channels. For higher metallicity cases, they multiply elemental abundances by the bulk scaling from solar, allowing for fractional changes in molecular abundances based on local temperatures. From the available phase curves for these models, we calculate the amplitude and offset by fitting a double sinusoid to the flux ($F$) in a similar manner as for the data reductions, using the equation 
\begin{equation} \label{eq: sin_fit}
F = A_{1}cos(\phi_1+\theta_1) + A_{2}cos(\phi_2/2+\theta_2)
\end{equation}
where $\phi$ is the phase, and A and $\theta$ are amplitude and offset, respectively. The overall amplitude and offset are then calculated from the value and phase of the maximum and minimum flux in the resultant phase curve. We also test fitting a single sinusoid, but find the double sinusoid in Equation \ref{eq: sin_fit} is preferred for the model phase curves. Single sinusoid fits result in up to 5\% difference in amplitude and 8$\degree$ difference in offset for the most extreme cases. For the noisier observational data, the single sinusoid is typically preferred due to having fewer terms to fit, although higher-precision observations may prefer higher-order phase functions (see Section \ref{sec:data reduction}). This consideration of single vs. double sinusoids may become increasingly important in the era of JWST phase curves when comparing observational trends to GCM results.

Additional background on the SPARC/MIT GCM and its underlying radiative transfer code is presented in \cite{Showman2009}, \cite{Adcroft2004}, and \cite{Marley1999}. Of note, employment of the correlated-\textit{k} distribution method for radiative transfer adds complexity and is not common among all GCMs. \cite{Roth2024} outlines specific planetary parameters held constant across each model (e.g., $T_{int}$=100 K, $R_p$=1.3 $R_J$, $\mu$=2.3).

One limitation in comparing the Roth Grid to the observed Spitzer population is the limited range of T$_{eq}$, set to a maximum of 2400 K in the grid. Six of the 30 planets in the Spitzer population have \mbox{T$_{eq}$ $\textgreater$ 2500 K}. At these higher temperatures, additional effects not considered in the grid (e.g., hydrogen dissociation, magnetism) are expected to have a significant impact, and so a comparison with these data in this regime is left to further study. Additionally, the Roth grid does not include clouds, which have been shown to significantly alter thermal phase curves \citep[e.g.,][]{Parmentier2021, Roman2021}. We include RM-GCM results that include clouds, along with cloudy models from previous grids (i.e., \cite{Roman2021}, \cite{Parmentier2021}), at various points in this work to provide some qualitative context for their impact.

\begin{table}[]
\hspace{-2cm}
\resizebox{1.2\columnwidth}{!}{%
\begin{tabular}{|l|cc|cc|}
\hline
\multicolumn{1}{|c|}{\multirow{2}{*}{Planet Name}} & \multicolumn{2}{c|}{Amplitude$^*$}           & \multicolumn{2}{c|}{Offset [$\degree$]}        \\
\multicolumn{1}{|c|}{} & 3.6                       & 4.5  & 3.6                       & 4.5   \\ \hline
HD 189733b             & \multicolumn{1}{c|}{0.73$\pm$0.02} & 0.54$\pm$0.03 & \multicolumn{1}{c|}{18.8$\pm$0.88} & 36.4$\pm$3  \\ \hline
WASP-43b                                           & \multicolumn{1}{c|}{\textgreater{0.91}} & 0.86$\pm$0.04 & \multicolumn{1}{c|}{12.2$\pm$1.7}  & 20.6$\pm$2   \\ \hline
HD 209458b             & \multicolumn{1}{c|}{-}    & 0.70$\pm$0.05 & \multicolumn{1}{c|}{-}    & 31.2$\pm$4  \\ \hline
WASP-14b               & \multicolumn{1}{c|}{\textgreater{0.95}}    & 0.67$\pm$0.04 & \multicolumn{1}{c|}{-9$\pm$1.3}  & 2.5$\pm$2.4   \\ \hline
WASP-18b                                           & \multicolumn{1}{c|}{\textgreater{0.93}} & 0.89$\pm$0.03 & \multicolumn{1}{c|}{-5.2$\pm$1}    & -0.9$\pm$2   \\ \hline
\multirow{2}{*}{WASP-12b}                          & \multicolumn{1}{c|}{0.78$\pm$0.06}         & \textgreater{0.89} & \multicolumn{1}{c|}{-}    & 73.6$\pm$4.8   \\
                       & \multicolumn{1}{c|}{-}    & 0.80$\pm$0.04 & \multicolumn{1}{c|}{29.3$\pm$5.3}  & 80.9$\pm$10.9  \\ \hline
WASP-19b               & \multicolumn{1}{c|}{0.91$\pm$0.04} & 0.81$\pm$0.06 & \multicolumn{1}{c|}{7.8$\pm$1.9}  & 15.9$\pm$3.2  \\ \hline
HAT-P-7b                                           & \multicolumn{1}{c|}{\textgreater{0.88}} & 0.46$\pm$0.09 & \multicolumn{1}{c|}{10.7$\pm$3.4} & -16.84$\pm$9.3 \\ \hline
Qatar-2b               & \multicolumn{1}{c|}{0.93$\pm$0.15} & \textgreater{0.55} & \multicolumn{1}{c|}{0.8$\pm$5.8}  & -5.2$\pm$5.4  \\ \hline
WASP-77 Ab             & \multicolumn{1}{c|}{0.49$\pm$0.04} & 0.61$\pm$0.03 & \multicolumn{1}{c|}{33.5$\pm$2.8}  & 16.3$\pm$2.5  \\ \hline
WASP-76b               & \multicolumn{1}{c|}{0.69$\pm$0.04} & 0.85$\pm$0.02 & \multicolumn{1}{c|}{0.7$\pm$0.5} & 0.7$\pm$0.2  \\ \hline
HAT-P-23b              & \multicolumn{1}{c|}{0.99$\pm$0.06} & 0.88$\pm$0.07 & \multicolumn{1}{c|}{33$\pm$2.8}  & 28.8$\pm$5.1  \\ \hline
KELT-14b               & \multicolumn{1}{c|}{-}    & 0.55$\pm$0.08 & \multicolumn{1}{c|}{-}    & 19.4$\pm$7.5  \\ \hline
WASP-33b               & \multicolumn{1}{c|}{0.86$\pm$0.01} & 0.85$\pm$0.01 & \multicolumn{1}{c|}{18.4$\pm$0.6}  & 22.3$\pm$0.5  \\ \hline
HD 149026b             & \multicolumn{1}{c|}{-}    & 0.56$\pm$0.08 & \multicolumn{1}{c|}{-}    & 0.2$\pm$4.3  \\ \hline
WASP-52b               & \multicolumn{1}{c|}{0.59$\pm$0.07} & 0.47$\pm$0.12 & \multicolumn{1}{c|}{-2.1$\pm$4.9}  & 31.8$\pm$7.8  \\ \hline
Qatar-1b               & \multicolumn{1}{c|}{0.63$\pm$0.09} & 0.52$\pm$0.15 & \multicolumn{1}{c|}{11$\pm$7}    & -8$\pm$5.8 \\ \hline
WASP-103b              & \multicolumn{1}{c|}{0.86$\pm$0.13}     & 0.83$\pm$0.05 & \multicolumn{1}{c|}{2$\pm$0.7}  & 1$\pm$0.4     \\ \hline
WASP-121b              & \multicolumn{1}{c|}{0.86$\pm$0.03} & 0.80$\pm$0.03 & \multicolumn{1}{c|}{-0.8$\pm$1.9}  & 0.4$\pm$1.7   \\ \hline
WASP-34b               & \multicolumn{1}{c|}{-}    & \textgreater{0.49} & \multicolumn{1}{c|}{-}    & 34.7$\pm$4.7  \\ \hline
WASP-140b              & \multicolumn{1}{c|}{-}    & 0.54$\pm$0.07 & \multicolumn{1}{c|}{-}    & -55.7$\pm$28 \\ \hline
WASP-95b               & \multicolumn{1}{c|}{-}    & \textgreater{0.91} & \multicolumn{1}{c|}{-}    & 20.7$\pm$2.1  \\ \hline
TrES-3b                & \multicolumn{1}{c|}{-}    & 0.51$\pm$0.05 & \multicolumn{1}{c|}{-}    & 61$\pm$15    \\ \hline
KELT-7b                & \multicolumn{1}{c|}{-}    & 0.78$\pm$0.03 & \multicolumn{1}{c|}{-}    & 20.$\pm$0.6  \\ \hline
WASP-74b               & \multicolumn{1}{c|}{-}    & 0.77$\pm$0.02 & \multicolumn{1}{c|}{-}    & 6.2$\pm$3.3   \\ \hline
KELT-20b               & \multicolumn{1}{c|}{-}    & \textgreater{0.85} & \multicolumn{1}{c|}{-}    & 3.9$\pm$2.2   \\ \hline
KELT-16b               & \multicolumn{1}{c|}{-}    & 0.93$\pm$0.04 & \multicolumn{1}{c|}{-}    & 25$\pm$4.2    \\ \hline
MASCARA-1b             & \multicolumn{1}{c|}{-}    & 0.91$\pm$0.04 & \multicolumn{1}{c|}{-}    & 3.8$\pm$3.5   \\ \hline
KELT-9b                & \multicolumn{1}{c|}{-}    & 0.61$\pm$0.02 & \multicolumn{1}{c|}{-}    & 18.7$\pm$2.2  \\ \hline
CoRoT-2b               & \multicolumn{1}{c|}{-}    & \textgreater{0.82} & \multicolumn{1}{c|}{-}    & -14.2$\pm$3.2  \\ \hline
\end{tabular}%
}
\caption{Measured phase curve amplitude and offsets from the best fit models to each Spitzer hot Jupiter observation. $^*$Amplitude is reported in the form (F$_{max}$-F$_{min}$)/F$_{max}$. Offset convention: positive is eastward, negative is westward.}
\label{tab:amps and offs}
\end{table}

\subsubsection{RM-GCM}
\label{subsubsec: RM-GCM}
We additionally run GCMs for a subset of the planets in this study using the RM-GCM \citep[v5.0,][]{RM-GCM}. While the bulk of the comparison between observations and models will be in reference to the Roth Grid discussed in the previous section, we use these models to cross-compare different GCMs in Section \ref{subsec: GCM Cross-Compare}. The dynamical core of the RM-GCM, as described in \citet{HoskinsSimmons1975} and adapted for hot Jupiters by \citet{Rauscher2010}, solves the hydrostatic primitive equations of meteorology in spectral space horizontally, with a vertical $\sigma$ (P/P$_{\rm surf}$) grid. All the models presented here are drag-free except for the ``magnetic drag'' cases, which apply the prescription of \citet{Rauscher2013magnetic} for a locally calculated, temperature-dependent zonal drag timescale assuming an aligned dipole with a surface field strength of 3 G. The dynamical core is coupled to a plane-parallel, two-stream radiative transfer routine which applies the algorithm of \citet{Toon1989} to determine heating and cooling rates. We employ picket-fence opacities with two thermal and three starlight channels, meant to approximate more accurate correlated-k treatments with less computational cost \citep[see, e.g.,][]{Lee2021PF}. We use the coefficients presented in Table 1 of \citet{Parmentier2015PF} to set picket-fence gas opacities (implicitly assuming solar metallicity and equilibrium chemistry without cold-trapping of TiO or VO). The picket-fence method is intended as an approximation of the correlated-\textit{k} distribution method employed in the Roth Grid, and so differences stemming specifically from radiative transfer should be considered a shortfall of the former. When clouds are present in the simulations, they are incorporated in the radiative transfer as sources of scattering and absorption following the methods of \citet{Malsky2024}.

Cloud presence, abundance, and properties are modeled almost exactly as in the ``compact nucleation-limited'' case of \citet{Malsky2024}, but with a more vertically extended cloud prescription (clouds can be up to 2.8 scale heights thick, compared to the ``compact'' 1.4 scale heights). To briefly summarize, we allow for the condensation of 8 species (KCl, Cr, SiO$_2$, Mg$_2$SiO$_4$, VO, Ca$_2$SiO$_4$, CaTiO$_3$, and Al$_2$O$_3$) wherever local conditions are cooler than the condensation curve for that species. We additionally truncate each cloud 2.8 scale heights (10 vertical layers) above the deepest point in a given atmospheric column where it can condense, determined separately for each species, to parameterize the impact of gravitational settling. Where a cloud is present, it is assumed to have mass equivalent to one tenth of the abundance of the limiting atomic constituent, assuming the atmosphere is well-mixed and solar composition. That condensed mass is then partitioned into particles with prescribed pressure-dependent sizes as in \citet{Roman2021}, fixed to 0.1 $\mu \rm m$ for P $< 10^{-2}$ bar and linearly increasing with P  at higher pressures to a size of 10 $\mu \rm m$ at 100 bar. This sets the cloud absorption and scattering properties, which are then incorporated into the radiative transfer, allowing cloud radiative feedback to actively shape the atmospheric temperature structure.

For each modeled planet, we conduct runs for four cases: clear drag-free atmosphere, cloudy drag-free atmosphere, clear atmosphere with magnetic drag, and cloudy atmosphere with magnetic drag. All planets are assumed to be tidally synchronized. We use T31 horizontal resolution (comparable to 4$^{\circ}$ gridded resolution) and 50 logarithmically spaced $\sigma$ levels spanning 6 orders of magnitude (including pressures from $10^2\sim 10^{-4}$ bar). Simulations are initialized with a single double-gray planet-average temperature profile assuming an internal effective temperature of 500 K for all cases \citep{Guillot2010}. Simulations are each run for 1000 planet days, long enough for the observable atmosphere to converge to a pseudo-steady state (evaluated based on convergence of the kinetic energy in each layer of the observed atmosphere).

We run RM-GCM models for 15 of the 30 planets analyzed in this work, motivated by numerical stability constraints of the GCM. The modeled planets are primarily those with $T_{\rm eq} < 1800$ K, as planets with higher equilibrium temperatures have shorter radiative and dynamical timescales, resulting in more model instabilities.Model stability is not set solely by $T_{\rm eq}$, however, and other parameters (e.g. gravity, rotation rate) also have an effect. Practically, we attempted models for all planets, then excluded those that could not be made to converge with fewer than 10,000 dynamical timesteps per orbit. Planets for which we run the RM-GCM are denoted with asterisks (*) in Table \ref{tab:datareduction}.

Subsequent phase curve generation for the RM-GCM models was performed using the ray-striking code of \citep{Zhang2017hires}. We assumed local chemical equilibrium \citep[using FastChem,][]{stock2018fastchem, stock2022fastchem} to set gas-phase absorber abundances, including opacity from H$_2$O, CH$_4$, CO, CO$_2$, FeH, C$_2$H$_2$, H$_2$S, HCN, K, Na, NH$_3$, TiO, and VO. Cloud abundances and radiative properties were set consistently with the GCM approach. Our approach does not account for depletion of gas-phase elemental reservoirs by condensation, but we expect the impact of this to be minimal given our assumption that only 10\% of the available cloud-forming budget can condense. Spectra were computed with opacity sampling at R = 10,000, then convolved with the Spitzer instrumental response in each filter and integrated. Planetary spectra were computed for 24 phases (15 degree increments starting at a phase of 0). To convert to F$_{\rm p}$/F$_{*}$, we used the NextGen stellar models \citep{hauschildt1999nextGen}, interpolated to each host star's properties with pyMSG \citep{Townsend2023}. This interpolation was not necessary for the Roth Grid models, for which host stars fall directly on the NextGen grid.

\section{Empirical Trend Analysis}
\label{sec:trend analysis}
As a part of our evaluation of the observed phase curves, we perform a number of different analyses to test for empirical trends present in the data. First, to determine whether our data reduction method results in broadly different conclusions than previous work, we re-perform many of the tests from \cite{Dang2025} and \cite{Swain2025}, which each present empirical analyses of the full Spitzer population. For comparison, we use the amplitude and offset values that we calculate and are presented in Table \ref{tab:amps and offs}, as well brightness temperatures that we calculate from the same fitted curves.  For these results, as well as those in Section \ref{sec:GCM}, we do not include the phase curves for WASP-12\,b or WASP-140\,b due to the anomalous nature of these planets. The former is likely subject to tidal deformation and has a phase curve structure poorly fit by the models we employ \citep{Akinsanmi2024}, while the latter is on an orbit with a non-zero eccentricity around a young star \citep{Hellier2017}. We note that our attempts to fit offsets to these planets' phase curves, though not used as grounds for their removal from this sample, result in significant outliers (70-80$\degree$ for WASP-12\,b, -55$\degree$ for WASP-140\,b) compared to both the Roth Grid and the remaining observed population.

\cite{Dang2025} compared amplitudes and offsets, as well as calculated dayside and nightside brightness temperatures, at 4.5 $\micron$ to measured planet parameters from literature: irradiation temperature, orbital period, radius, mass, and stellar temperature. They find that linear trends are only preferred between brightness temperatures (both day- and nightside) and irradiation (both $T_{irr}$ and $T_{*}$), which does not inform an understanding of the planets' dynamics. In replicating these tests with our results, we reach the same conclusions. \cite{Dang2025} also interrogated the planets' bond albedos and heat recirculation efficiencies, which we do not repeat.

\cite{Swain2025} focused on comparing their phase curves, at both 3.6 and 4.5 $\micron$, to: equilibrium temperature, radius, orbital period, and surface gravity. Similar to \cite{Dang2025}, they found increasing dayside flux with increasing temperature, though with some evidence of non-linearity in the trend. This last aspect is reliant on the results for KELT-9\,b, though, whose 4050 K equilibrium temperature far exceeds the rest of the observed population. Uniquely, they considered also \textit{combinations} of the four key parameters listed above. Specifically, they combined all four parameters, and allowed the exponent of each to vary, reporting by R$^2$ (coefficient of determination) which variation most strongly correlates with phase curve amplitude. At 3.6 $\micron$, they found a correlation between amplitude and $R_p^{0.5}T_{eq}^{-0.1}g^{-0.5}P^{-1}$, and at 4.5 $\micron$ a correlation with $R_p^{1.1}T_{eq}^{-0.4}g^0P^{-0.9}$.

Though we do not repeat the same statistical technique, we do assess whether, by Bayesian Information Criterion (BIC), a linear trend in these same combinations is preferred over a flat line. We find that it is preferred for both Spitzer channels, emphasizing the robustness of the observational results across data reduction methods. However, the agreement is only true when we use absolute amplitudes (in ppm), as in \cite{Swain2025}. When using the fractional amplitudes reported in Table \ref{tab:amps and offs}, no such trends persist.

\begin{figure}
\centering
\includegraphics[width=\columnwidth,trim={0 0 0 0},clip]{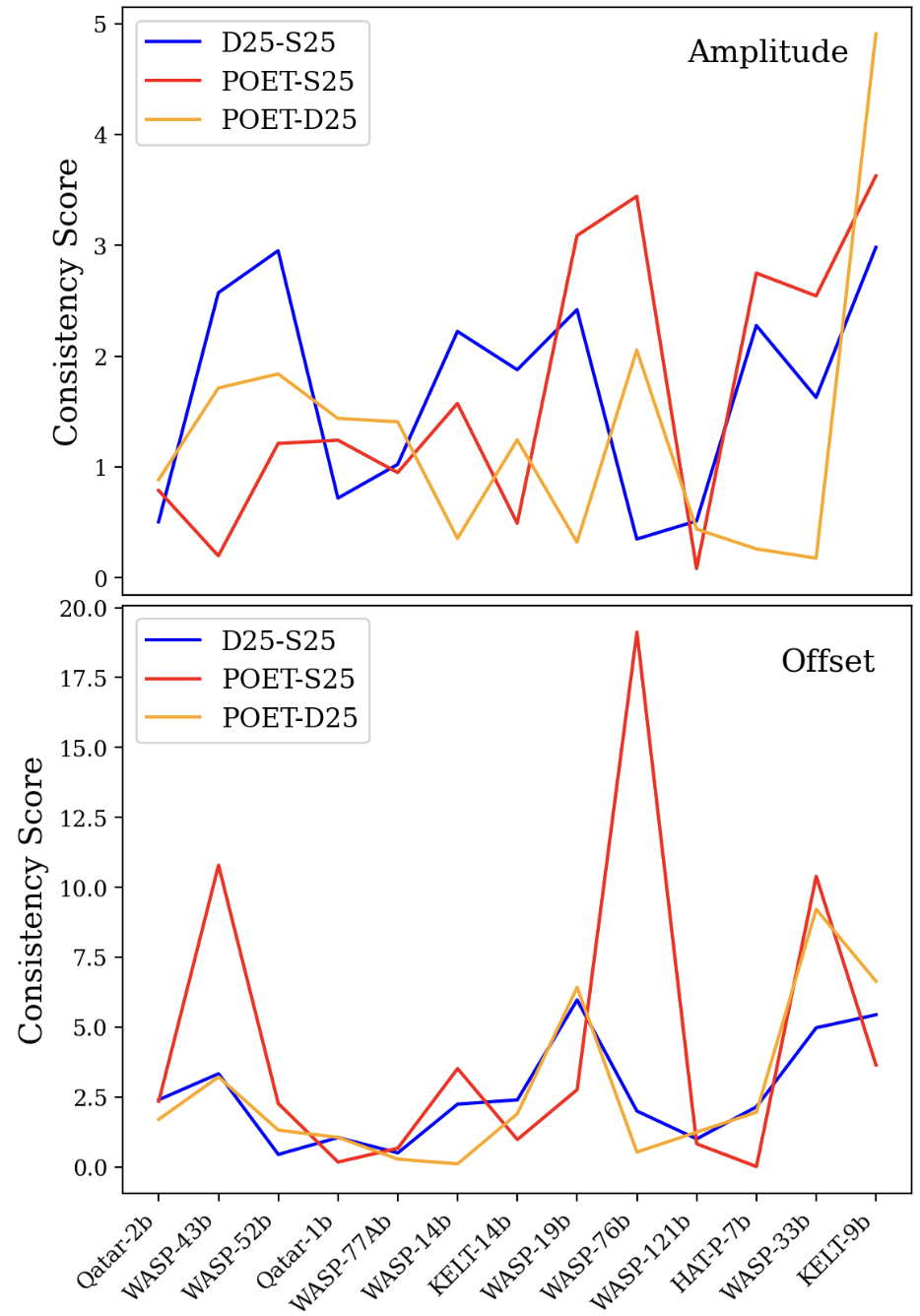}
    \caption{Comparison of the POET results against those from \cite{Dang2025} (D25) and \cite{Swain2025}. Consistency scores are calculated from the method in \cite{Decocq2026}, essentially denoting the number of $\sigma$ away each measured value is from that from a different reduction. We see no systematic disagreement with one method against the other two, but note that the two hottest planets (KELT-9\,b and WASP-33\,b) have differing results across all three works, and that the two planets fit with POET using a fixed BLISS map (WASP-43\,b and WASP-76\,b) strongly disagree, driven primarily by the unusually small uncertainties in these data.}
    \label{fig:consistency scores}
\end{figure}

To more directly compare our phase curve fits to previous results, we also follow the method of \cite{Decocq2026} to determine the consistency of our amplitudes and offsets with those derived by \cite{Dang2025} and \cite{Swain2025} for 13 planets with reported values across both works (we exclude KELT-1\,b, which is primarily classified as a brown dwarf, and WASP-12\,b, as discussed earlier in this section). They define a consistency score, essentially scaling differences in offsets and amplitudes across reductions by the quadrature sum of their respective uncertainties. We repeat this across all three population studies, and find no systematic bias whereby one reduction technique gives consistently different values for either offset or amplitude, supporting our matching results for the trend analyses. We show the resulting values in Figure \ref{fig:consistency scores}.

We do highlight a few instances where the POET results differ noticeably (i.e., $>5\sigma$) from those from previous work. The two uniquely different planets are WASP-76\,b and WASP-43\,b. Though their phase curve amplitudes are largely consistent with the other reductions, the offsets differ from the \cite{Swain2025} results by over $10\sigma$. This is largely attributable to the use of the fixed BLISS map in the POET reductions for two reasons. First, this allows for especially small uncertainties. Coupled with the consistently small uncertainties in \cite{Swain2025}, this can result in inflated consistency scores. \cite{Dang2025} report much larger uncertainties, and as such WASP-76\,b appears consistent to within $0.5\sigma$ of their results. Second, use of a fixed BLISS map allows for removal of the degeneracy between intrapixel flux variations and astrophysical signals, which manifests primarily in offset measurements \citep{May2020}. The two planets with the next greatest divergence from previous results are WASP-33\,b and KELT-9\,b, both of which have poor consistency scores in offset from \cite{Decocq2026}, meaning all three reductions find different results. These are the two hottest planets across the entire Spitzer population, and so their high signal-to-noise phase curves yield particularly small uncertainties in the fitted parameters. Ultimately, this has little effect on population-level results because the median amplitude and offset values are all close together in comparison to typical errors for other planets. In our GCM comparison in later sections, these planets both fall outside of the temperature ranges considered by current GCM grids, making theoretical comparison of these results difficult within the scope of this work.

\begin{figure}
\centering
\includegraphics[width=\columnwidth,trim={0 0 0 0},clip]{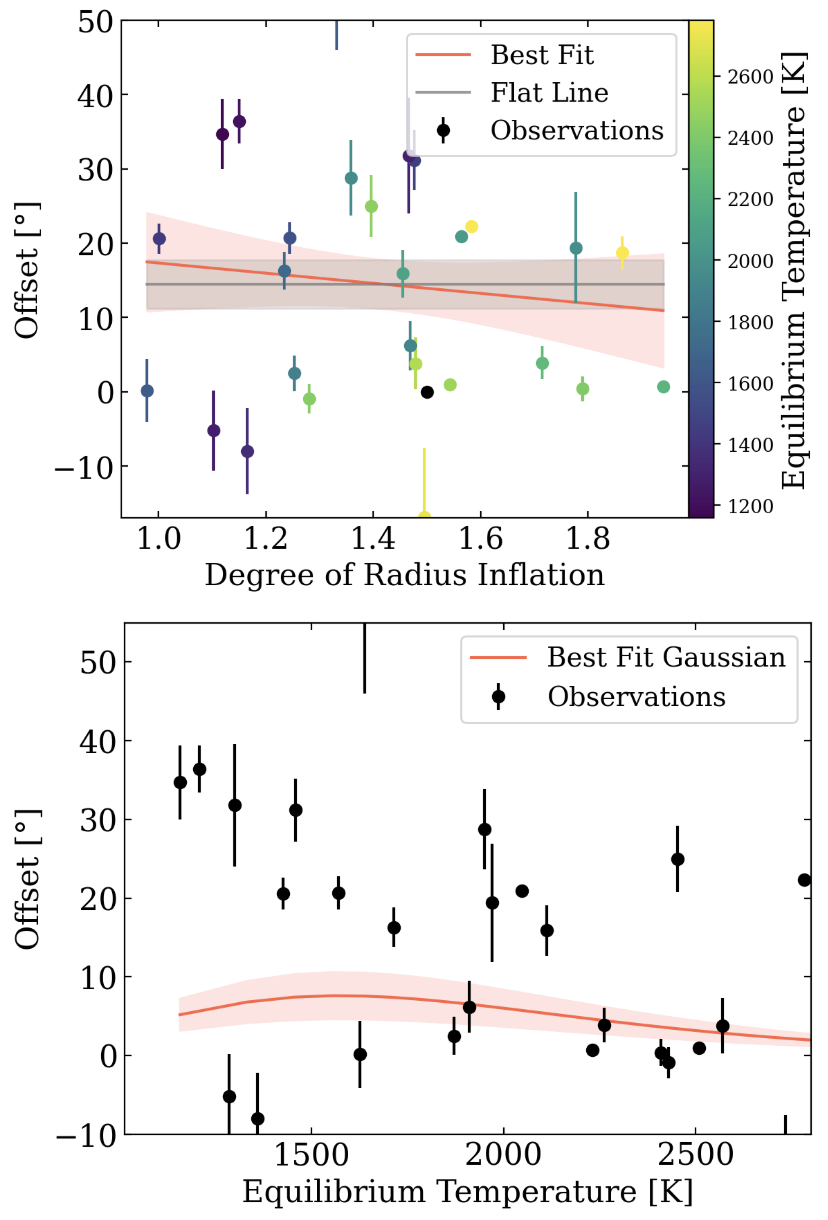}
    \caption{\textbf{Top:} Degree of radius inflation versus measured phase curve offset, in order to evaluate for evidence of Ohmic dissipation (as a source for inflation) imprinted on evolved planet dynamics. A slight negative trend is preferred by BIC, but this is consistent with a flat line within 1 $\sigma$. The trend also vanishes when considering only ultra-hot ($\textgreater{2000}$ K) Jupiters, where magnetic effects on phase curve offset are expected to be more prominent. \textbf{Bottom:} Testing a separate prediction from Ohmic dissipation, where model populations exhibit a gaussian trend in equilibrium temperature versus offset. We show here that such a trend is not supported by the Spitzer data.}
    \label{fig:ohmic dissipation}
\end{figure}

Last, we uniquely test our results against two theoretical predictions based on the influence of Ohmic dissipation, where energy is dissipated in a planet's deep atmosphere from drag on ionized winds in the presence of a magnetic fields \citep{Batygin2010}. Multiple theoretical works explore how the presence of Ohmic dissipation could effect atmospheric dynamics (e.g., \cite{Batygin2010}, \cite{Thorngren2024}, \cite{Schmidt2025}). For one, it is expected to result in inflated radii over the evolution of hot Jupiters \citep{Batygin2010}. Since the presence (and magnitude) of the dissipation is linked to a planet's magnetic field, which in turn should induce drag and decrease the hotspot offset, we can postulate that more highly inflated hot Jupiters may correlate with smaller phase curve offsets. To determine the degree of radius inflation for each planet in the Spitzer population, we calculate the expected uninflated radius using the prescription from \cite{Thorngren2024}:

 \begin{equation} \label{eq: rad inflate}
R_{uninf} = 0.96+0.21*log_{10}M_p-0.2*(log_{10}M_p)^2,
\end{equation}
and divide each planet's current measured radius by that value. We then determine whether there exists a trend in decreasing offset with increasing radius inflation. Figure \ref{fig:ohmic dissipation} shows the results. We find that a slight negative linear trend is favored by BIC, although this trend is consistent with a flat line at 1 $\sigma$. Further, when we consider only the planets with T$_{eq}>$ 2000 K, where we expect magnetic drag to have a more substantial effect, the trend vanishes.

We also explore a prediction by \cite{Schmidt2025} that, in the presence of Ohmic dissipation, model populations suggest phase curve offset ($\phi$) should scale as a Gaussian relation
    \begin{equation} \label{eq: ohmic diss}
\phi \propto e^{(logF - logF_0)^2/2\omega},
\end{equation}
where F is incident flux and $\omega$ is the Gaussian width (F$_0$ and $\omega$ values fit from model populations by \cite{Thorngren2024}). Based on this relationship, offset would peak at T$_{eq}$ $\sim$ 1575 K (T$_{eq}$ correlates directly with incident flux) and decrease toward lower and higher temperatures. We find, as seen in Figure \ref{fig:ohmic dissipation}, that offsets in the data do not fit this Gaussian shape. We see both a subset of near-zero offsets at low temperatures and a continued increase in offset with lowering temperature for the remaining data, which is more consistent with typical expectations from GCMs. 

\begin{table*}[]
\hspace{-3cm}
\begin{tabular}{|l|c|c|c|c|c|}
\hline
\multicolumn{1}{|c|}{\textbf{Planet Name}} & \textbf{Metallicity [M/H]} & \textbf{C/O} & \textbf{Instrument(s)} & \textbf{Molecule(s)} & \textbf{Reference} \\ \hline
HD 189733b & 0.4$\pm$0.5               & 0.3$\pm$0.1      & KPIC                        & CO           &  \cite{Finnerty2024} \\ \hline
WASP-43b   & 0.2$^{+0.61}_{-0.42}$       & 0.75$\pm$0.15       & JWST MIRI/LRS               & H$_2$O, CO, NH$_3$ &   \cite{Yang2024} \\ \hline
HD 209458b & 0.1$^{+0.41}_{-0.40}$                & 0.054$\pm$0.08     & JWST NIRCam                 & H$_2$O, CO$_2$     &   \cite{Bachmann2025} \\ \hline
WASP-14b   & -                  & -             & -                           & -            & - \\ \hline
WASP-18b   & 2.45$^{+0.31}_{-0.29}$                & $\sim$1       & HST/WFC3 + Spitzer          & CO           &   \cite{Sheppard2017} \\ \hline
WASP-12b   & -0.5-1.3                 & 0.5$^{+0.2}_{-0.3}$             & HST/WFC3                           &H$_2$O           & \cite{Kreidberg2015b} \\ \hline
WASP-19b   & 0.23$^{+0.46}_{-0.23}$                & 0.77$\pm$0.16           & JWST NIRSpec/PRISM          & H$_2$O, CO$_2$, CO &  \cite{Saha2025} \\ \hline
HAT-P-7b   & -0.87$^{+0.38}_{-0.34}$              & \textless{1}     & HST/WFC3 + Spitzer + Kepler & N/A          &   \cite{Mansfield2018} \\ \hline
Qatar-2b   & -                  & -             & -                           & -            & - \\ \hline
WASP-77 Ab & -0.91$^{+0.24}_{-0.16}$              & 0.36$\pm$0.1     & JWST NIRSpec/G395H          & H$_2$O, CO      &   \cite{August2023} \\ \hline
WASP-76b   & -0.70$^{+1.27}_{-0.93}$              & 0.59$\pm$0.14 & Gemini-S/IGRINS             & H$_2$O, CO, OH  &  \cite{Mansfield2024} \\ \hline
HAT-P-23b  & -                  & -             & -                           & -            & - \\ \hline
KELT-14b   & UNK                & -             & -                           & -            &   \cite{Stangret2024} \\ \hline
WASP-33b   & 1.52$^{+0.35}_{-0.52}$               & -    & CFHT/WIRCam + HST + Spitzer & H$_2$O, CO      &   \cite{Zou2026} \\ \hline
HD 149026b & 1.3$^{+0.19}_{-0.12}$                 & 0.67$^{+0.06}_{-0.27}$           & JWST NIRCam                 & CO$_2$          &  \cite{Gagnebin2024} \\ \hline
WASP-52b   & sub-solar/solar & -             & JWST NIRISS                 & H2O          &  \cite{Fournier2025} \\ \hline
Qatar-1b   & -                  & -             & -                           & -            & - \\ \hline
WASP-103b  & 1.4$^{+0.32}_{-0.4}$                 & \textless{0.9}             & HST/WFC3 + Spitzer          & CO           &  \cite{Kreidberg2018} \\ \hline
WASP-121b  & -0.77 - 0.5        & 0.73$\pm$0.14        & HST/WFC3                    & N/A          &   \cite{Changeat2024} \\ \hline
WASP-34b   & UNK                & -             & -                           & -            &   \cite{Challener2022} \\ \hline
WASP-140b  & -                  & -             & -                           & -            & - \\ \hline
WASP-95b   & -                  & -             & -                           & -            & - \\ \hline
TrES-3b    & -                  & -             & -                           & -            & - \\ \hline
KELT-7b    & 0-1.2               & 0.6$\pm$0.58           & JWST NIRSpec/G395H          & H$_2$O, CO$_2$     &   \cite{Ahrer2025} \\ \hline
WASP-74b   & 0.03$^{+0.61}_{-0.65}$               & 0.85$^{+0.72}_{-0.51}$    & HST/WFC3 + Spitzer          & CH$_4$          &   \cite{Fu2021_W74} \\ \hline
KELT-20b   & 0.59$^{+0.2}_{-0.39}$               & 0.45$\pm$0.21   & HST/WFC3 + Spitzer + Tess   & H$_2$O, CO      &   \cite{Fu2022} \\ \hline
KELT-16b   & -                  & -             & -                           & -            & - \\ \hline
MASCARA-1b & 0.62$^{+0.28}_{-0.55}$               & 0.68$^{+0.12}_{-0.22}$      & CRIRES+                     & H$_2$O, CO, Fe  &   \cite{Ramkumar2023} \\ \hline
KELT-9b    & -                  & -             & -                           & -            & - \\ \hline
CoRoT-2b   & -1.24$^{+0.75}_{-0.55}$      &  0.91$^{+0.08}_{-0.17}$           &  Gemini-S/IGRINS        & H$_2$O, CO           &  \cite{Shu2026} \\ \hline 
\end{tabular}
\caption{Metallicity measurements for those planets with reported values. All values have been converted to logarithmic units with respect to solar values for consistency.  In Figure \ref{fig:sigma diff_combined} we test fixing the Roth Grid metallicities to those closest to these measurements versus leaving the metallicity free (i.e., using the [M/H] that results in the closest phase curve fit to the data). We note that the large uncertainties and the range of instruments and molecules used make population-level analysis using metallicity measurements difficult.}
\label{tab:metallicity}
\end{table*}

\section{Comparison with GCMs}
\label{GCMs}
\subsection{Roth Grid}
\label{sec: Roth Grid}
In order to ground our analysis in theory, we compare the amplitudes and offsets we calculate from our observations with those from the Roth Grid. We accomplish this through a multi-layered approach. First, we consider whether the overall scatter in possible amplitudes and offsets from the Roth Grid represents the scatter of our observed values, or, more simply, does the Roth Grid encompass our observations? Next, we assess, to the extent that it is possible, whether the planetary properties which drive changes in amplitude and offset within the Roth Grid correspond to those of the observed population.

\begin{figure*}
    \centering    \includegraphics[width=\textwidth]{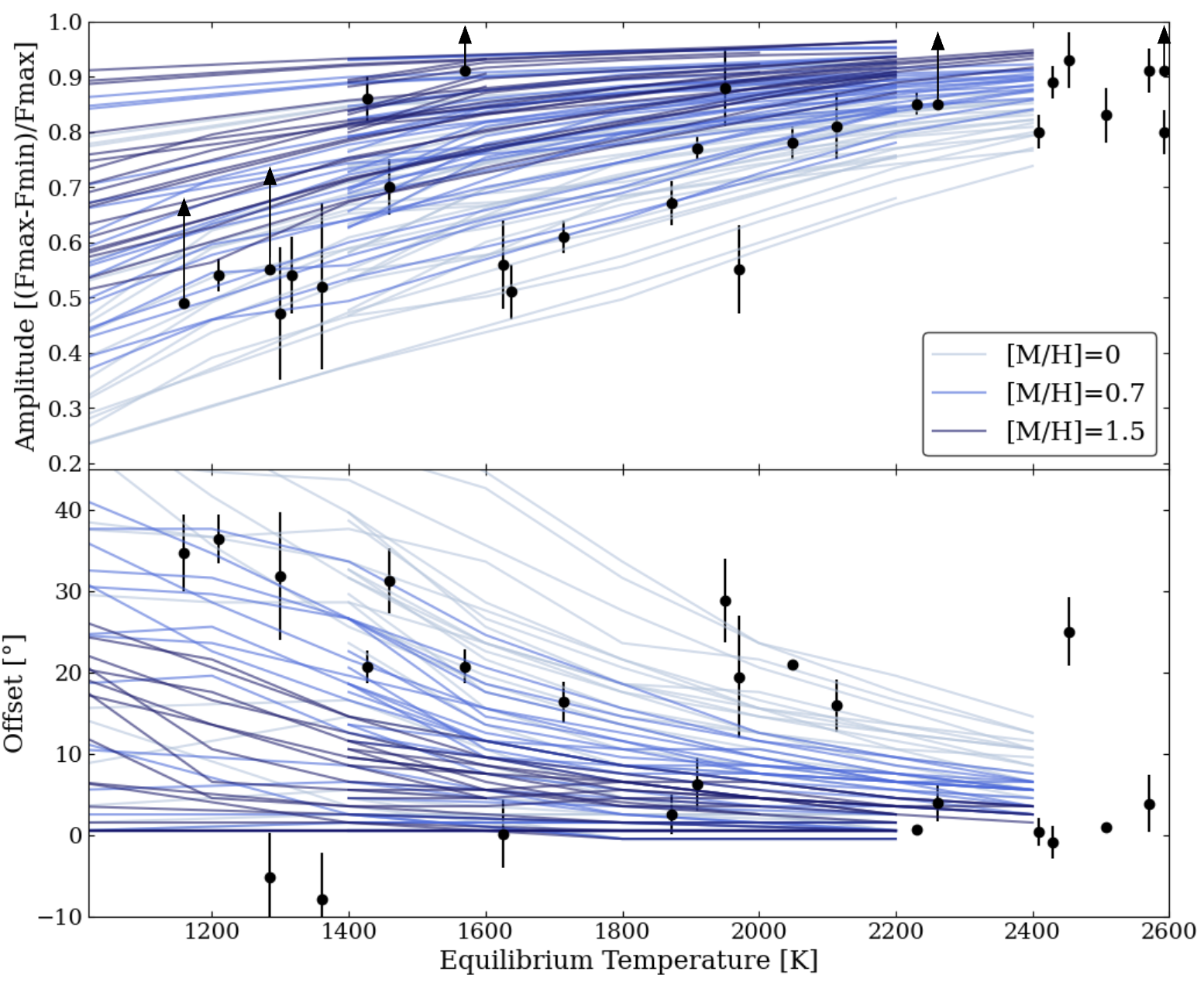}
    \caption{A comparison of the amplitudes and offsets of the observed Spitzer population (black points) with the full grid of GCM models by \cite{Roth2024} (Roth Grid) at the 4.5 $\micron$ bandpass. Each blue line represents model planets where all parameters are kept the same, varying only equilibrium temperature. Darker shading represents higher metallicity. Here we highlight the \cite{Roth2024} prediction that, at higher metallicities, the photosphere sits at lower pressures and manifests in larger amplitudes and lower offsets. We add here a visualization of the full scatter in possible values, which is significant at low-to-moderate temperatures. We see that this scatter encompasses that of the observed population. In this work we explore further whether observed metallicities motivate the range in measured amplitudes and offsets in the same manner as the Roth Grid.}
    \label{fig:metallicity}
\end{figure*}

 Although we reference the results at 3.6 $\micron$ in Section \ref{subsec: 3.6 Results}, the smaller sample size (15 versus 30 curves, of which only 11 overlap with the Roth Grid in temperature space) and larger uncertainties in comparison with the 4.5 $\micron$ observations preclude a robust analysis of these data. Therefore, unless otherwise stated, for comparisons between the Roth Grid and the Spitzer observations, we refer to those at 4.5 $\micron$.

% We then test how simulated measurements vary with changes in each modeled planet parameter, to check whether modeled trends exist in the Spitzer bandpasses independent of choices made across the remainder of the parameter space. We consider, when possible, how well these variations match with those with measured values among the observed population. We also consider the subset of grid points which most closely match the period, gravity, and equilibrium temperature of each observed planet to determine which choices of metallicity, drag, and TiO/VO best fit the measured offset and amplitude, and how closely these `best fits' align with the measured values.

In Figure \ref{fig:metallicity} we show the full range of predicted amplitudes and offsets across the Roth Grid as a function of $T_{eq}$, the parameter for which the greatest number of grid points exist. We see immediately that the scatter in the grid well represents the scatter in the observed planets. At lower temperatures, we expect a wide range of offsets and amplitudes, narrowing down to only high-amplitude, low-offset results in the ultra-hot regime. The question remains, however, whether the physical reason for this scatter in the GCMs is an accurate reflection of the properties of the observed planets.

When interrogating the effect of individual parameters, we reiterate the \cite{Roth2024} prediction that metallicity influences both amplitude and offset (i.e., high metallicity model planets consistently have higher amplitude and lower offset than lower metallicity planets, regardless of the drag timescale, gravity, or presence of optical absorbers; similarly predicted by \cite{Lewis2010} and \cite{Zhang2018}). \cite{Roth2024} discuss this relationship as relating to the increased opacity at higher metallicities driving the photosphere out to lower pressures, where shorter radiative timescales inhibit heat redistribution. Knowledge of the true metallicity of hot Jupiters, however, remains elusive. Various factors, including absence of existing measurements, differences in instruments and retrieval techniques, and large uncertainties, make population-level comparisons that include metallicity a significant challenge. We can still, though, attempt a more constrained comparison using the existing data. Table \ref{tab:metallicity} outlines metallicity and C/O measurements for the Spitzer hot Jupiter population, including the instruments employed and the detected molecules from which the values are derived. 

\begin{figure*}
    \centering    \includegraphics[width=\textwidth]{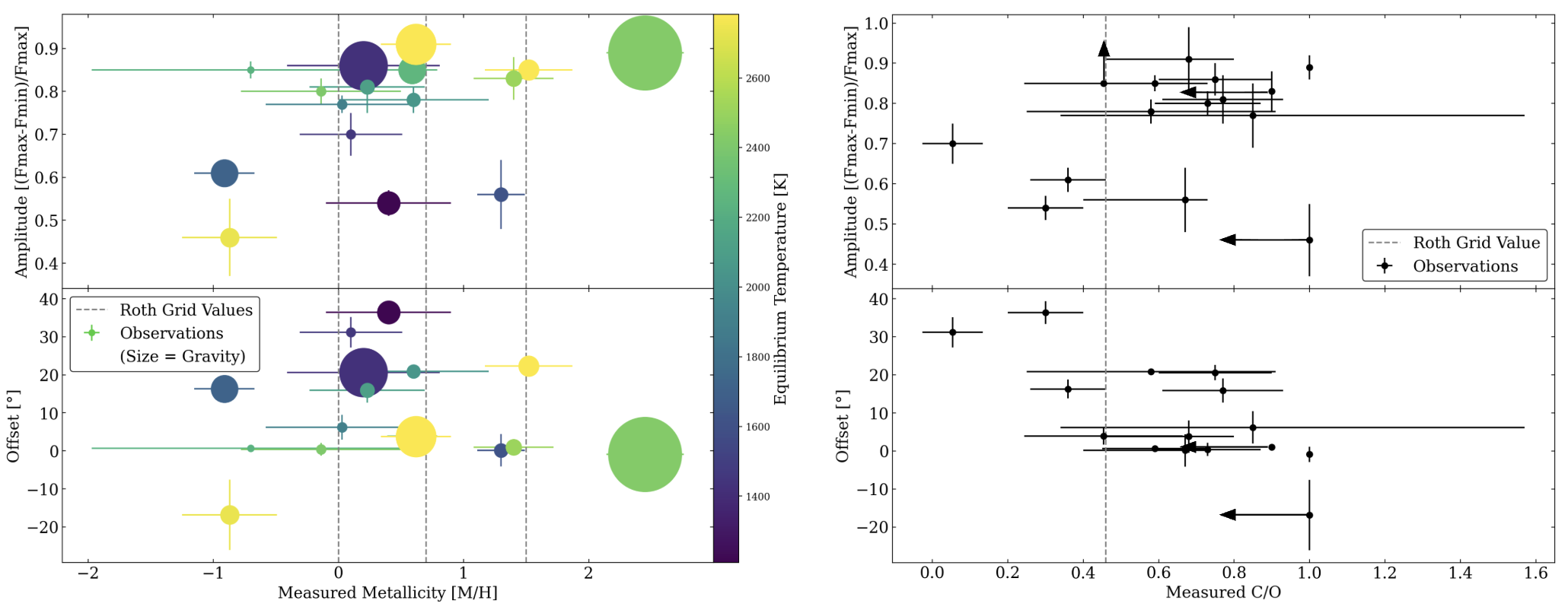}
    \caption{\textbf{Left:} Comparison of measured metallicities (with uncertainties) from Table \ref{tab:metallicity} to those used in the Roth Grid, along with measured gravities and equilibrium temperatures. Per \cite{Roth2024}, increasing values for each of these three parameters are each expected to reduce a planet's radiative timescale and thus increase amplitude and decrease offset. In the data we see significant scatter across all parameters, and also see difficulty matching planet metallicities to those in the grid due to large uncertainties and to a sub-solar population. \textbf{Right:} Comparison of measured C/O from Table \ref{tab:metallicity} to value used for all Roth Grid models. We see significant scatter and large uncertainties in the C/O measurements, in addition to several planets with values inconsistent with solar. This may be as similarly impactful as bulk metallicity when considering the 4.5 \micron observations, which overlap with both CO and CO$_2$ absorption features.}
    \label{fig:metallicity_co}
\end{figure*}

To assess whether our observations agree with the Roth Grid regarding the effect of metallicity, we first consider empirically the measured metallicity versus amplitude and offset, which we show in the left panel of Figure \ref{fig:metallicity_co} (along with gravity and equilibrium temperature -- increasing each of these is also expected to shorten radiative timescales at a given metallicity). We see significant scatter, such that neither observable appears to change as a function of metallicity. We also see that the spread in observed metallicity values and their uncertainties are large in comparison with the grid values. This complicates our second test, 
where we directly compare models both with and without applying constraints from the measurements in Table \ref{tab:metallicity}. 

\begin{figure*}
    \centering    \includegraphics[width=\textwidth]{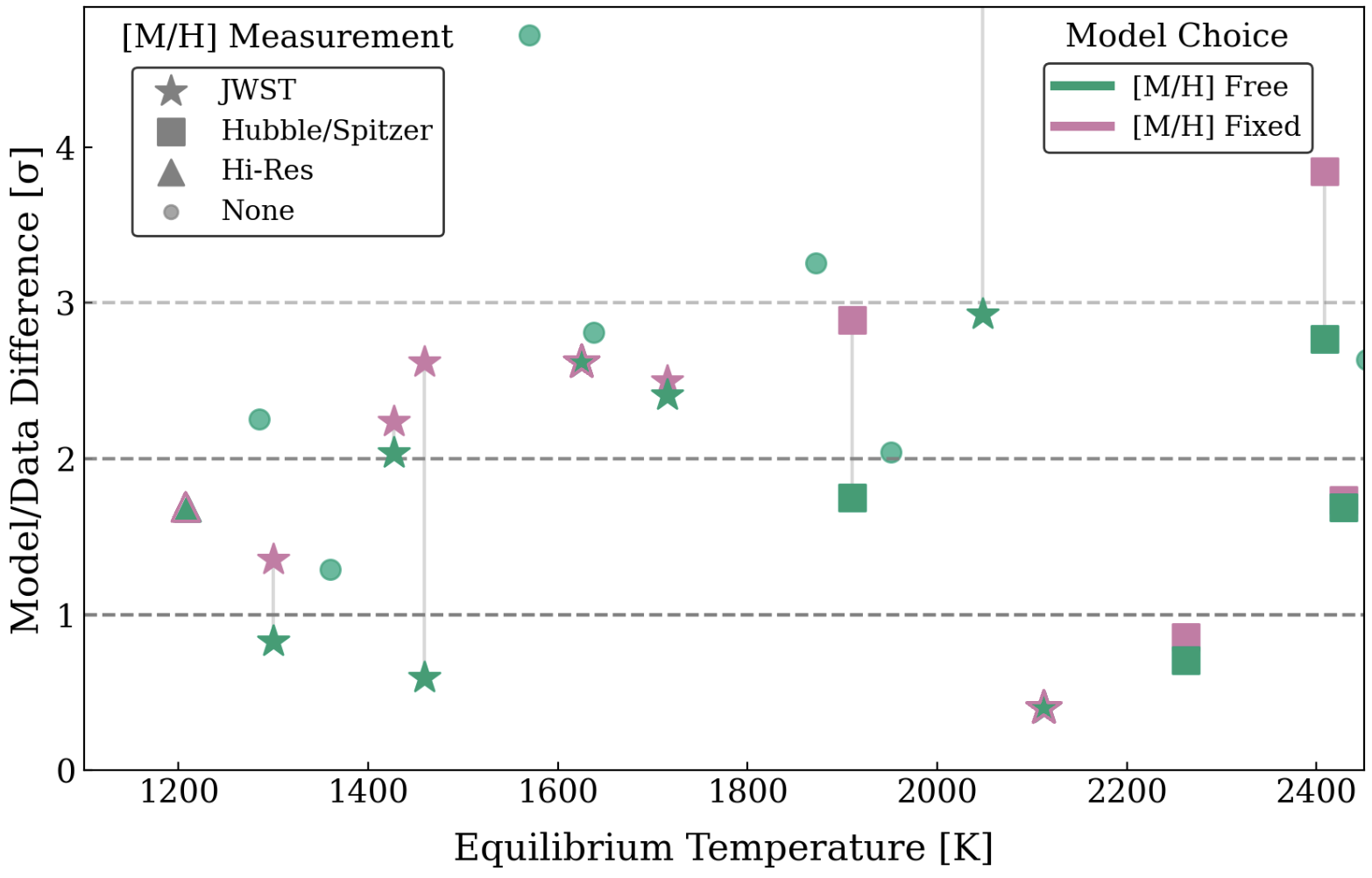}
    \caption{Measures of the difference (in $\sigma$) between the results of the observed phase curves and the most closely matching models within the Roth Grid. Each observation is compared against the grid models which most closely match the planet's equilibirum temperature, gravity, and period. For the green points, the drag, presence of TiO/VO, and metallicity are left as free parameters in the models. For the brown points, metallicity is fixed at the value closest to constraints from observations \textbf{as shown in Table \ref{tab:metallicity}} (when present). While in a few cases (green outlined in brown), the observed metallicity matches the best-fit value, in most cases applying a metallicity constraint makes the fit \textit{worse}.}
    \label{fig:sigma diff_combined}
\end{figure*}

In Figure \ref{fig:sigma diff_combined}, we quantify the difference between individual observations and the Roth Grid. To do this, we consider the subset of grid models which most closely match the period, gravity, and equilibrium temperature of each observed planet. Leaving these parameters fixed, we allow the metallicity, drag timescale, and TiO/VO presence to vary, and select the model whose phase curve amplitude and offset are closest to those for a given observation (i.e., lowest average data-model $\sigma$ difference across both amplitude and offset). Next, we perform the same comparison but instead fix each model's metallicity to the value closest to the value reported in Table \ref{tab:metallicity}, if one exists. In the first case (metallicity as a free parameter), we find that only 8 of the 23 observed planets which overlap the grid's temperature limits have phase curve measurements consistent within 2 $\sigma$ of the closest model. While these comparisons are to grid points instead of bespoke models, and so not precisely matching, e.g., equilibrium temperature and surface gravity, we do see that a data-model discrepancy exists that is not as clearly apparent when looking at the population as a whole (as in Figure \ref{fig:metallicity}). 

Based on observed metallicity constraints, we can fix the metallicity for 12 of these 23 planets. For 3 of these 12 planets, the results remain the same -- the closest model had a metallicity matching the measured value. For the remaining 9 planets, informing the metallicity of the models results in worse fits to the data.  Whether this impact is attributable to the data, the models, or both merits further consideration. As Table \ref{tab:metallicity} demonstrates, we currently rely on a range of different instruments and molecular abundances to build population-level lists of metallicities. Further, the uncertainties in our measurements are often significant in light of the expected impact of metallicity on phase curve measurables (see again Figure \ref{fig:metallicity_co}). For example, the Roth Grid models for [M/H] = 0.0, 0.7, and 1.5. From JWST transmission spectroscopy, KELT-7\,b has [M/H] = 0-1.2 \citep{Ahrer2025}. Applying a metallicity constraint of [M/H]=0.7, near the middle of this range, severely impacts the fit between the modeled and observed phase curves. We measure a 21$\degree$ offset, which matches closely with the grid if we allow [M/H]=0.0. The grid does not, however, produce offsets \textgreater{$\sim$10$\degree$} for [M/H]=0.7. This result, then, could indicate that either the planet's true metallicity is solar, at the low end of the observed range, or that the models are not accounting for all relevant physical processes present in this planet's atmosphere that would either influence the heat redistribution or the altitude of the photosphere. 

An additional consideration is that the models assume a solar C/O, regardless of metallicity. As evident in the right panel of Figure \ref{fig:metallicity_co} appreciable scatter (and large uncertainties) exists in the measured C/O for individual planets, so it may be the case that varied C/O (note that Spitzer's 4.5 $\micron$ bandpass overlaps with both CO and CO$_2$ absorption regions) has an influence on the observations that is not captured in the models, where higher C/O would have a similar effect as higher bulk metallicity. Current constraints, however, make characterizing such an effect challenging. In the example of KELT-7\,b, the reported C/O is consistent to 1 $\sigma$ with anywhere from sub-solar to 2x solar.

\begin{figure}
\centering
\includegraphics[width=\columnwidth,trim={0 0 0 0},clip]{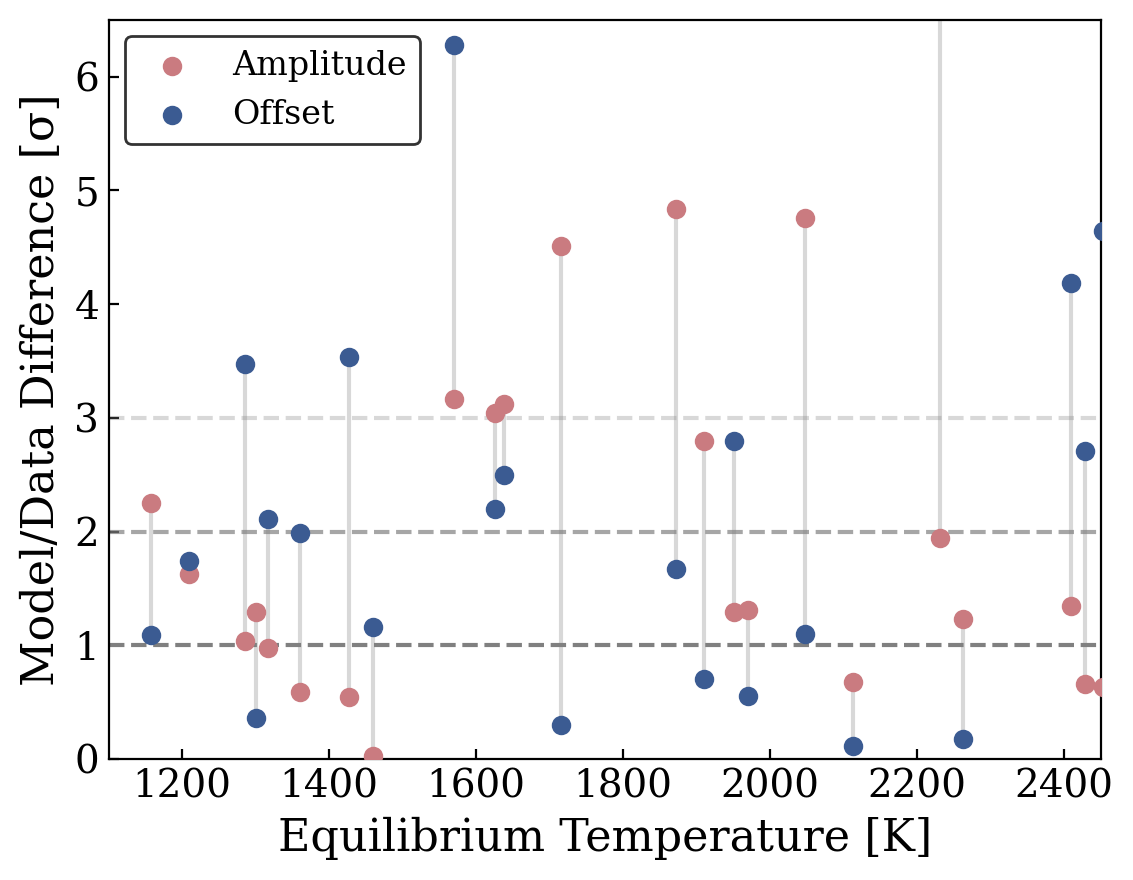}
    \caption{Differences (in $\sigma$) between the calculated amplitude (red) and offset (blue) from the observations versus those from the closest Roth Grid point for each planet in the Spitzer population. Each comparison is done for the subset of models with the most closely matching period, equilibrium temperature, and gravity, varying only metallicity, drag, and the presence or absence of TiO/VO.}
    \label{fig:sigma diff_amp_off}
\end{figure}

\begin{figure*}
    \centering    \includegraphics[width=\textwidth]{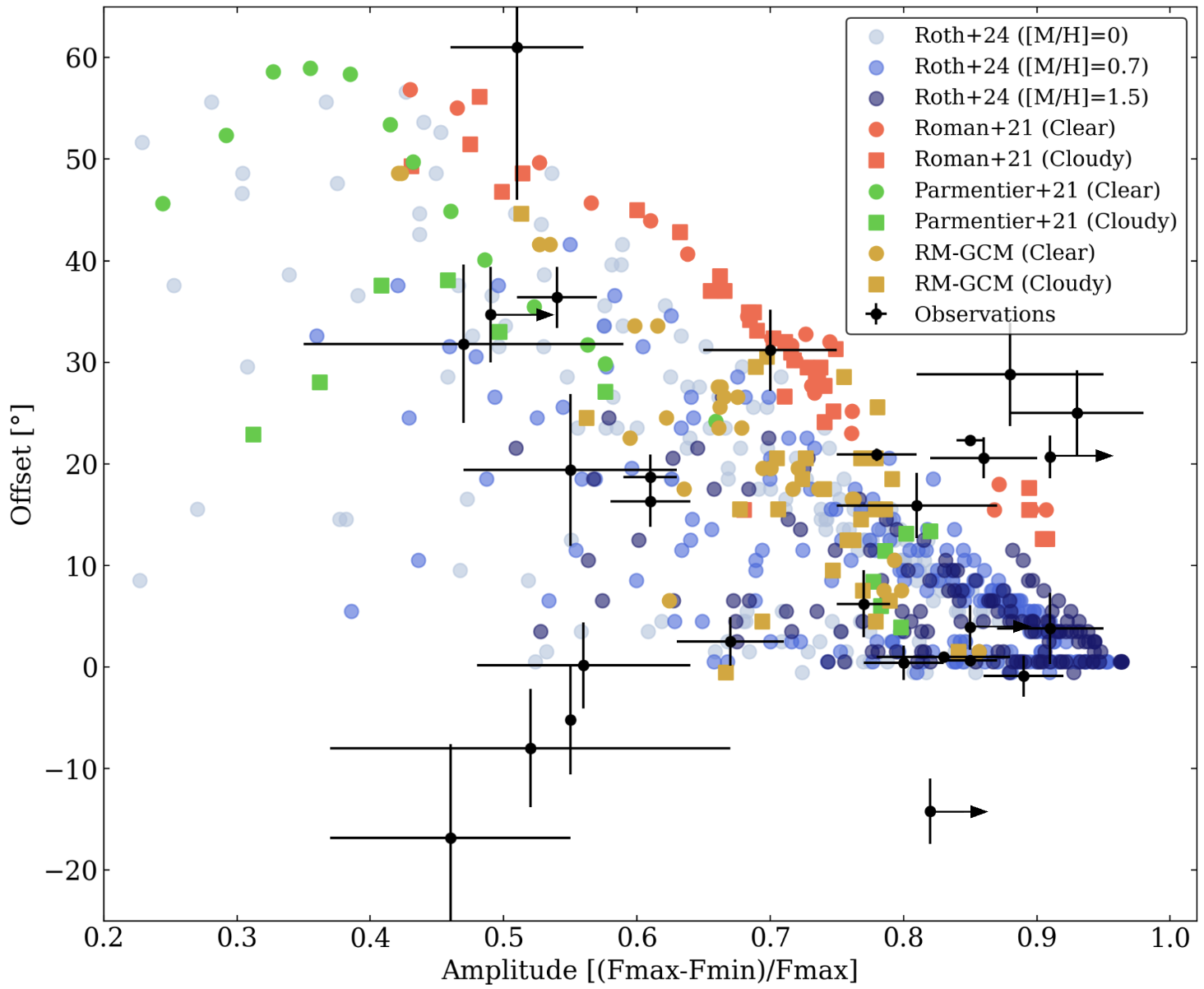}
    \caption{Amplitude versus offset for the observations (in black), as well as for the Roth Grid (shaded by metallicity), the RM-GCM results (with and without clouds), and two additional grids from literature \citep{Roman2021, Parmentier2021}. The various models reveal an expansive, overlapping coverage of the parameter space. They all roughly agree on a cutoff above which model planets cannot exhibit both high amplitude \textit{and} high offset.}
    \label{fig:amp vs off}
\end{figure*}

To understand which specific observable (amplitude or offset) more greatly influences the data-model differences, we also consider each one separately. Figure \ref{fig:sigma diff_amp_off} breaks out the difference in offset and amplitude individually between the observations and the closest models identified for Figure \ref{fig:sigma diff_combined} (with metallicity kept free). We find that for 11 of the 23 overlapping planets, one of the two observables is discrepant with the models at over 3 $\sigma$. It appears difficult to replicate both the amplitude and the offset of the observed phase curves with the GCMs, regardless of the temperature regime. As \cite{Decocq2026} note in comparing different reductions of the Spitzer phase curve population, offset is the observable most sensitive to instrument systematics and the way they are handled across different reduction methods. Focusing then only on the amplitudes in Figure \ref{fig:sigma diff_amp_off}, we see the greatest mismatch in the 1600-2000 K temperature regime. This is a statistically significant bump, as a tophat function spanning 1600-1900 K is strongly preferred by BIC ($\Delta BIC = 2376$) over a flat line. As is visible in Figure \ref{fig:metallicity}, the measured amplitudes for planets in this region cluster around the lower edge of expected results, likely driving this mismatch. \cite{Roth2024} point out that optical absorbers may have a stronger effect at just this temperature band, but this is accounted for in the grid. Clouds are not, however, and while we show in Figure \ref{fig:amp vs off} and later in this work that for certain cloud prescriptions we tend to see higher amplitudes, there do exist predictions for larger-sized particle clouds which predict lower amplitudes (e.g., \cite{Parmentier2021}). Similar cloud types condensing at similar temperatures makes logical sense, although many other factors contribute to cloud formation. Focusing on this specific temperature regime for theoretical comparisons of complex cloud types in GCMs may prove interesting when compared to these results.

Returning to the full population, we also consider our results in amplitude versus offset parameter space, which we show in Figure \ref{fig:amp vs off}. Here, we again show that the full diversity of the Roth Grid is required to explain the diversity of observed results, for which we observe a wide range of phase curve offsets for any given amplitude. We also include the RM-GCM results, as well as those from two previous works presenting smaller grids that employ the same two GCMs (\cite{Parmentier2021}, using SPARC/MITgcm, and \cite{Roman2021}, using RM-GCM) to provide further examples of the impact of clouds on modeled predictions. 

\begin{figure*}
    \centering    \includegraphics[width=\textwidth]{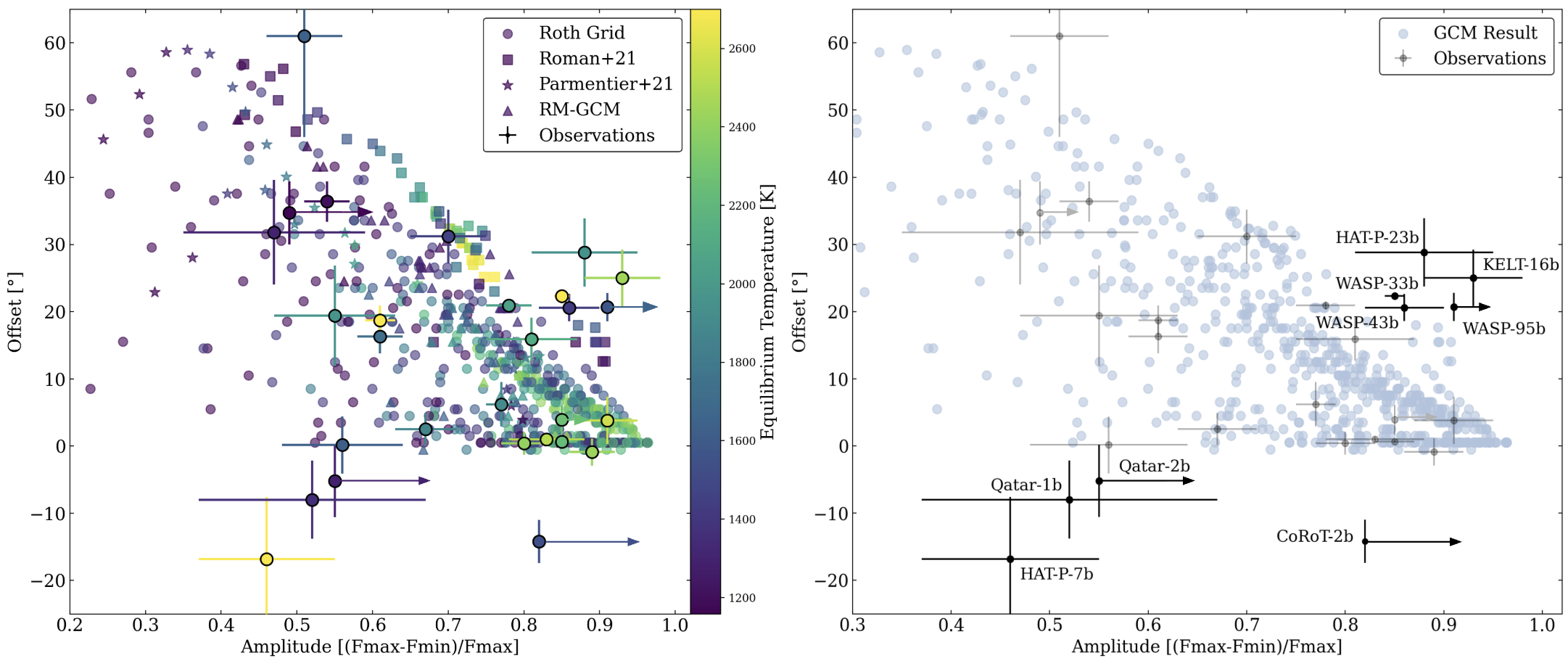}
    \caption{\textbf{Left:} Amplitude versus offset showing the same points as Figure \ref{fig:amp vs off}, but color-coded by temperature. \textbf{Right:} Highlighting in amplitude versus offset space which observed planets are inconsistent by at least 1 $\sigma$ with any GCM result. The planets exhibiting westward offsets cannot be fit by the GCMs used in these grids, although they can with other models that consider induced magnetic fields or novel dynamical regimes (e.g., \cite{Rogers2014, Rogers2017, Hardy2025, Boning2025, Dietrich2025}). The high-amplitude, high-offset cases in the top right of the figure, though, represent results not predicted by theory and warrant follow-up to confirm.}
    \label{fig:amp vs off other plots}
\end{figure*}

Several observed planets, which are labeled in Figure \ref{fig:amp vs off other plots}, rest outside of the amplitude-offset space covered by the various grids. The negative (westward) offsets of Qatar-1\,b, Qatar-2\,b, CoRoT-2\,b, and HAT-P-7\,b are not replicated by the GCMs employed in these works; however, multiple other studies considering instabilities from induced magnetic fields (e.g., \cite{Rogers2014, Rogers2017, Hardy2025, Boning2025}), more complex dynamical regimes (e.g., \cite{Dietrich2025}), or significantly sub-synchronous rotation \citep{Rauscher2014}, do predict such offsets, including for the specific case of HAT-P-7\,b. We also, though, identify another subset of observed planets with large amplitudes and moderate-to-high offsets that none of the GCMs predict: HAT-P-23\,b, WASP-33\,b, KELT-16\,b, WASP-43\,b, and WASP-95\,b. We leave it to future work to determine what physical processes could manifest these results, although the fact that a number of the closest model results include clouds suggests that perhaps a cloud prescription not covered in these works could help reproduce the measurements. Follow-up with more precise instruments (e.g., JWST) to corroborate the results of these observations would also be beneficial, as their amplitudes from Spitzer have large uncertainties in several cases. As a case for both points, WASP-43\,b is the only of these outlier planets observed so far by JWST, and the results of eclipse mapping suggest a lower (8$\degree$) offset (though at longer MIRI/LRS wavelengths) \citep{Hammond2024}. Further, specific GCM comparison to HST, Spitzer, and JWST phase curves for WASP-43\,b is suggestive of nightside clouds impacting the observations \citep{Teinturier2024}. Similar evaluation of the remaining planets would help inform whether new theory is truly required, or else if the model cutoff is robust as shown or with an adjustment for additional cloud parameterizations.

We can check for a few additional factors that could relate to these outlier planets. The cutoff in GCM results evident in the upper right of Figure \ref{fig:amp vs off} for the model results follows a linear trend in amplitude-offset space discussed by \cite{Roth2024}. They find that values for short-period planets \footnote{Period in the Roth Grid is determined by applying a 'normalized period' term at various equilibrium temperatures based on the stellar type (i.e., for a given equilibrium temperature, a model planet with a cooler star will have a shorter period) \citep{Roth2024}. Here, 'period' refers specifically to 'normalized period'.}, dominate among those that cluster near this cutoff, with longer-period planets representing the higher-scatter results down and to the left of the region. This suggests the potential that planets which are either more highly irradiated or which rotate more rapidly than those considered in the GCM grids could have phase curve observables which fill space above and to the right of the grids. The five outlier planets, though, cover a wide range of periods and equilibrium temperatures, making such a suggestion unlikely.

Additionally, no GCM accounts for all the physical processes which are known to influence phase curves. \cite{Roth2024} identify the Roth Grid as specifically missing  H$_2$ dissociation, magnetic drag, and clouds, but adding each of these should generally serve to \textit{decrease} offsets, although they may have competing effects on amplitude. The anomalous Spitzer planets, to the contrary, exhibit higher-than-expected offsets. Indeed, magnetic drag and clouds are included in other GCM results shown in Figure \ref{fig:amp vs off}, without greatly altering the amplitude-offset space covered by models. No GCM grid yet includes all three effects.

In Figure \ref{fig:amp vs off other plots}, we add a temperature dimension to the combined GCM and observation results. This first allows us to see the diversity in the outlier planets. Both the westward-offset planets and those with high-amplitude/high-offset measurements span nearly the full range of temperatures from the observed population. Apart from these, however, the results which overlap with the GCM grids generally fit with model expectations for the matching temperature regimes. We also note that the hottest (\textgreater{2400} K) planets which exist outside of the temperature limits of the grids exhibit significant scatter in their results, ranging from low amplitude and westward offset to high amplitude and moderately high eastward offset. This suggests that the general trend of increasing amplitude and decreasing offset for ultra-hot Jupiters may break down in the extreme cases of the hottest planets.

% We see again that at lower temperatures (\textless{$\sim$ 1600} K), nearly any combination of amplitude and offset below an apparent cutoff is possible for hot Jupiters, depending on other parameter choices. 
% % Between the Roth Grid and the additional \cite{Parmentier2021} results, we see 23 models with amplitude $\textless{0.4}$, with offsets ranging 5-60$\degree$. Only one observation, however, is within 1 $\sigma$ of being consistent with such low values.  
% At higher temperatures, the Roth Grid cuts off at T$_{eq}$ = 2400 K. 5 of our observed planets exceed this value. The range of modeled amplitudes and offsets for the highest (\textgreater{2200} K) temperature planets, extending 0.6-0.95 and 0-30$\degree$, respectively, nearly exactly matches that of the highest temperature Spitzer planets. However, the three high-temperature planets (KELT-9\,b, WASP-33\,b, KELT-16\,b) with appreciable offsets are also among the hottest of the entire observed population and all exceed 2400 K. 

\begin{figure}
\centering
\includegraphics[width=\columnwidth,trim={0 0 0 0},clip]{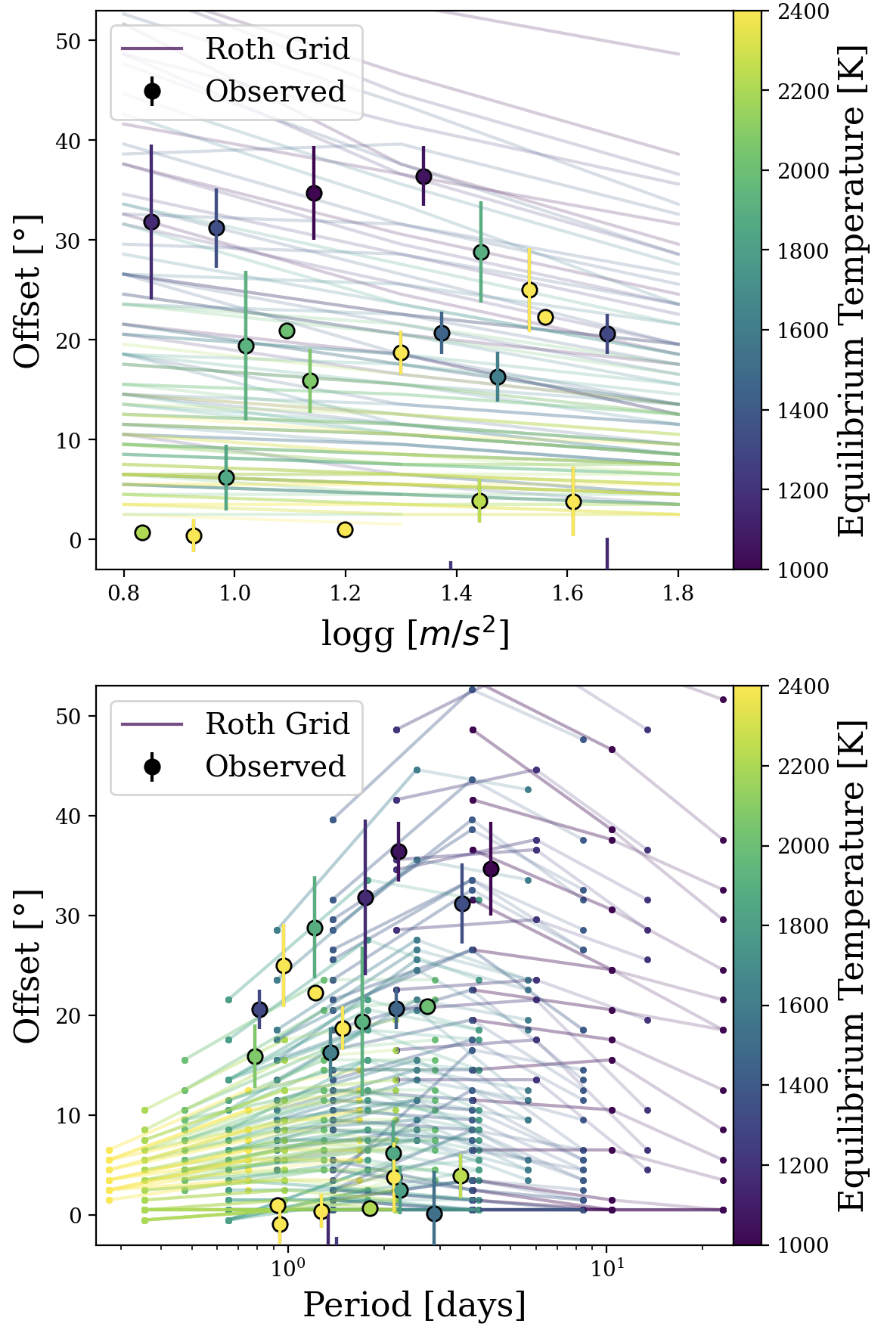}
    \caption{\textbf{Top:} Gravity versus offset for the observed population and the Roth Grid. Each line represents the model phase curve offset with all parameters kept constant except for gravity. While the grid predicts decreasing offset with increasing gravity, no such trend exists in the data, even when considering sub-populations of similar temperature (i.e. points with like colors on the plot), as was explored previously by \cite{May2022}. \textbf{Bottom:} Period versus offset for the observed population and the Roth Grid. Again, each line represents model phase curve offsets when all parameters are kept constant, this time changing only period. Many of the lines show the parabolic shape identified by \cite{Roth2024}. We show in the data that for the lowest temperature (purple) planets, it remains possible for this trend to persist, but no longer-period results yet exist to fit a parabola.}
    \label{fig:period gravity trends}
\end{figure}

Lastly, we follow up specifically on empirical trends tentatively identified by \cite{May2022} and \cite{Davenport2025} from smaller sets of Spitzer observations -- namely offset vs. period and offset vs. gravity -- in the context of the GCM results. We compare our larger sample to the Roth Grid, the results of which are visualized in Figure \ref{fig:period gravity trends}. In gravity space, as expected, model offsets decrease with increasing gravity for lower-temperature (\textless{1600 K}) hot Jupiters. At higher (\textgreater{2000 K}) temperatures, offsets remain nearly constant at values of \textless{10$\degree$}, regardless of gravity. Though \cite{May2022} had suggested evidence for a similar trend in the data for a smaller population, we do not identify a trend in offset and gravity, either in the full population or in subsets of temperature regimes. 
%At lower (\textless{1600 K}) temperatures, we see a step drop in offset as we transition to higher gravities, though this is inconsistent with any smooth linear trend with the number of observations obtained. %%a duplicate of a previous sentence 
% At these higher temperatures, the observational results are sporadic and suggestive of the scatter evident when a range of other planetary parameters are considered. Again, though, we see high-temperature, high-offset observations that are unexplained by the grid.

In period space, the Roth Grid exhibits a parabolic trend in offset discussed in greater detail by \cite{Roth2024}, where there exists a peak in offset somewhere between 1-10 days, depending on temperature, with decreasing values at lower and higher periods. They attribute this to the competing balance between different components of circulation, rotational and divergent, which drive heat redistribution on the planet. At shorter periods, the rotational element dominates, and drives larger eastward offsets with increasing period. At longer periods, the divergent element dominates, which reduces offset. They find that the period at which this turnover occurs varies with equilibrium temperature. In Figure \ref{fig:period gravity trends}, we show period versus phase curve offset for both the Roth Grid and the Spitzer population, shaded by equilibrium temperature. In the data, when considering only the low ($T_{eq}<1400K$) temperature planets, the results do not rule out such a trend, in agreement with previously identified observational trends of increasing offset with orbital period \citep{May2022,Davenport2025}; however, still no longer-period measurements exist to facilitate fitting a turnover. At higher temperatures, significant scatter exists in the observations.

To further test the relationship between period and offset, or, more explicitly, rotation rate versus offset, we require observations of planets with longer periods, and also sufficient sub-populations with similar stellar host types (to help disentangle rotational and irradiation regimes). The longest period hot Jupiter in the Spitzer population has a period just over 4 days, but results for planets approaching 10-day periods will allow for more comprehensive analysis. Leveraging partial phase curves or eclipse maps with JWST will be advantageous for acquiring these data without prohibitively long observations \citep[e.g.,][]{Valentine2025}. Beyond JWST, while Ariel will devote approximately 10\% of its time to Tier IV targets, to include phase curve science, the current target list is limited to those with periods of less than 5 days, which will not allow a further investigation of this relationship \citep{Charnay2022}. Future missions, including Ariel, should consider the benefits of long period phase curve science for unlocking hot Jupiter atmospheric dynamics, and enable the ability to stare at single systems for 10+ days.

\begin{figure}
\centering
\includegraphics[width=\columnwidth,trim={0 0 0 0},clip]{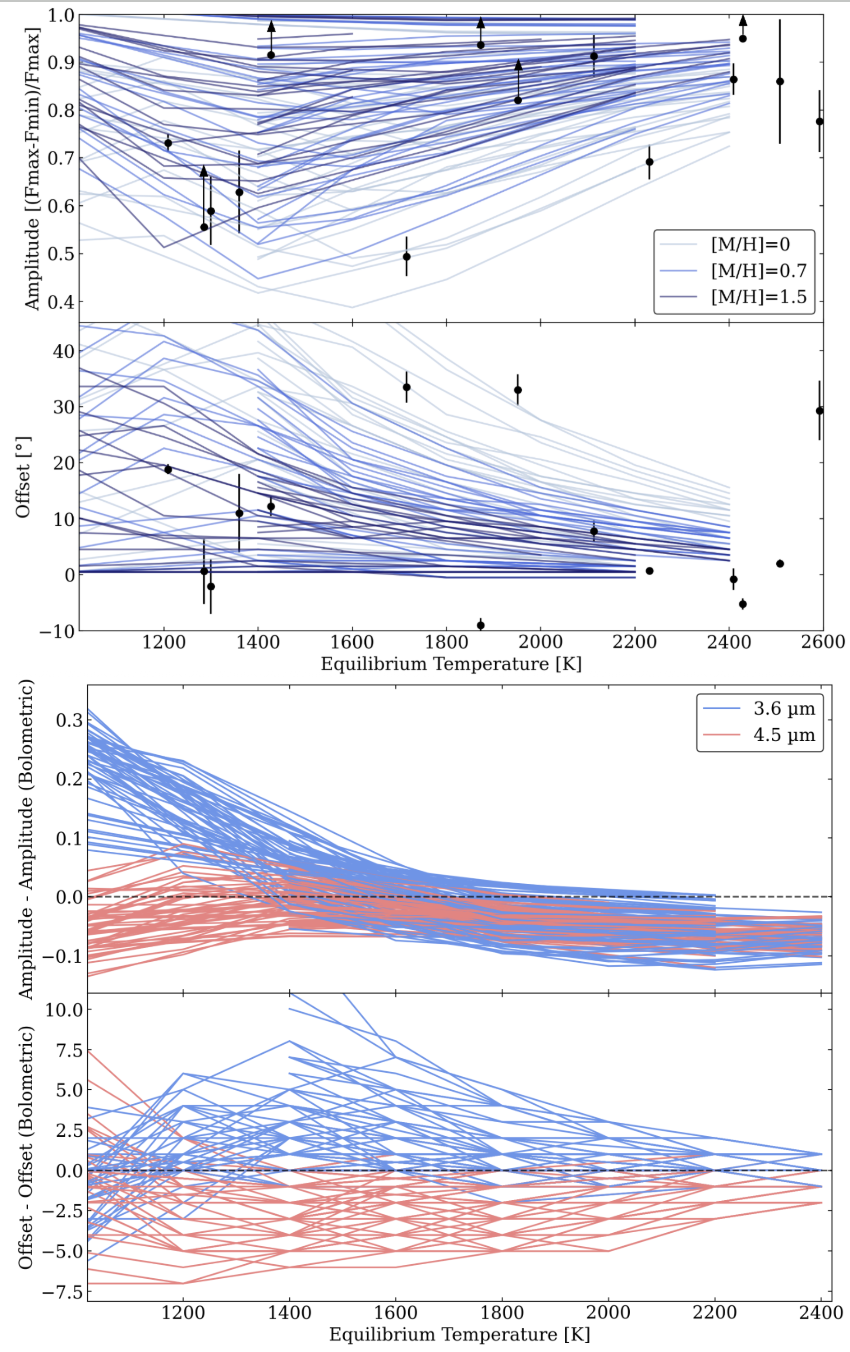}
    \caption{\textbf{Top:} The same plot as Figure \ref{fig:metallicity} for the 3.6 µm photometric band. The colored lines represent Roth Grid models with all parameters held constant except equilibrium temperature, with the Spitzer observation fits overlaid in black. The models predict a trough (peak) in amplitude (offset) anywhere between 1200-1600 K depending on the parameter choices, though few observations exist against which to compare. \textbf{Bottom:} A comparison of the fitted amplitudes and offsets in the Roth Grid for each Spitzer photometric bandpass versus those for the grid's bolometric phase curves. We clearly see divergence at low temperatures at 3.6 $\micron$ (higher amplitude, lower offset).}
    \label{fig:ch 1 results}
\end{figure}

\subsubsection{3.6 µm Results}
\label{subsec: 3.6 Results}
When comparing the Roth Grid to our 3.6 $\micron$ Spitzer observations we find, as is generally the case for the 4.5 $\micron$ results, the scatter in amplitude and offset values across the full Roth Grid encompasses the scatter in our data, as seen in Figure \ref{fig:ch 1 results}, although we reiterate that only 11 planets overlap with the grid in equilibrium temperature. This, plus data quality concerns, makes a detailed comparison using metallicity, as we do at 4.5 $\micron$, challenging. As an example, for our two 3.6 $\micron$ observations with low amplitudes that \textit{only} overlap with low-metallicity models (WASP-77A\,b and WASP-76\,b), both planets have measured sub-solar metallicities. However, WASP-77A\,b has a commensurately large offset, while that of WASP-76\,b is near-zero. Both planets have previously been shown to exhibit strong systematics at 3.6 $\micron$ \citep{May2021, Davenport2025}, though. 

Were the 3.6 $\micron$ measurements more bountiful and reliable, their analysis in concert with the 4.5 $\micron$ results would likely prove highly valuable. In the bottom panel of Figure \ref{fig:ch 1 results}, we compare the Roth Grid phase curve observables at 3.6 and 4.5 $\micron$ each to those of the grid's bolometric curves. We see that at high temperatures, the phase curve amplitudes should agree, while they diverge at lower temperatures (potentially due to transition from CO- to CH$_4$-dominated carbon regimes). Likewise, the offsets are expected to behave differently at each wavelength. Considering such trends in data would allow us to minimize the effect of absolute differences between our GCM predictions. This can be leveraged even further with spectroscopic phase curve observations, where we can consider phase curve amplitudes and offsets as functions of not only planet parameters, but also of wavelength.

\subsubsection{Comparison with Previous Work}

We discuss a comparison of empirical findings from the POET reductions to those from \cite{Dang2025} and \cite{Swain2025} in Section \ref{sec:trend analysis}, and show agreement on trend from results for both of those works. Here, we assess the data-model comparison across the reductions to test the dependence on this element for our findings. To do this we examine a few questions explored in this work from the POET results: do GCM grid results encompass the diversity of observed phase curve parameters (explored across multiple axes), and does the theoretical effect of metallicity manifest in observations? For this we specifically focus on the results from \cite{Dang2025}, as \cite{Swain2025} does not report offsets or amplitudes for the full population, and its amplitude values are not able to be converted to the fractional values used in this work. 

Comparing against the full Roth Grid, we again see that the scatter is representative between the observations and models, although the \cite{Dang2025} results find a significant number of westward offset planets at temperatures above the range of the grid, while the measurements in this work are more consistent with near-zero, although both reductions agree that the very hottest planets (i.e., WASP-33\,b and KELT-9\,b) exhibit moderate-to-high eastward offsets contrary to expectations. One additional planet, KELT-14\,b has both offset and amplitude outside of possible model values for a planet of its $\sim 2000K$ temperature. Both this work and \cite{Swain2025} find more moderate values in line with theory, highlighting the variance in individual results across reductions despite overall agreement at the population level. Comparing against the Roth Grid and other grid results, as with Figure \ref{fig:amp vs off}, we find similarly that there exist, in addition to the westward offset planets, a sub-population of high-amplitude and high-offset results which are inconsistent with any GCM.

\begin{figure}
\centering
\includegraphics[width=\columnwidth,trim={0 0 0 0},clip]{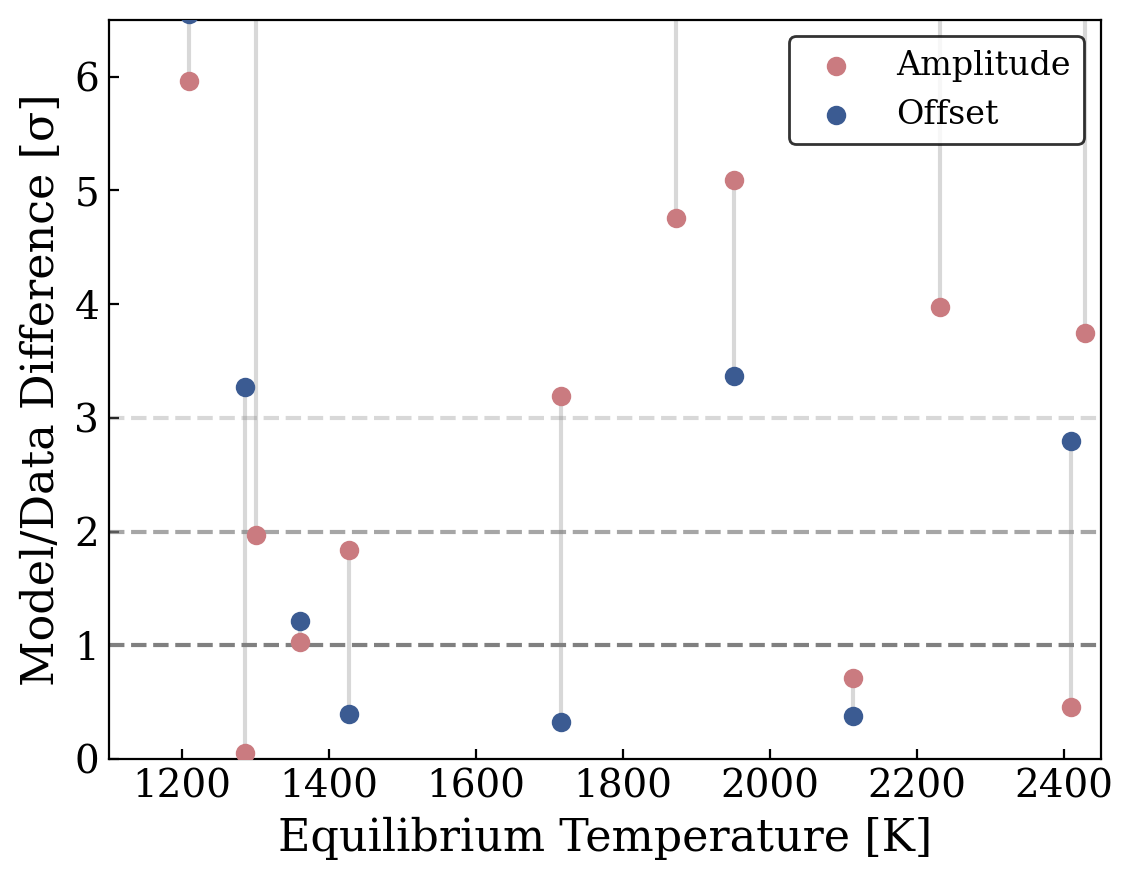}
    \caption{The same plot as Figure \ref{fig:sigma diff_amp_off} for the 3.6 \micron results. $\sigma$ differences between amplitude (red) and offset (blue) between the observations and closest Roth Grid points show that only 3 of the 12 observed planets which overlap with the grid in temperature space have reasonable agreement with the models, largely driven by very poor offset fits as expected from the strong systematics of this observing channel (plot scaled to match Figure \ref{fig:sigma diff_amp_off}; offset differences above the top are all $>$10 $\sigma$).}
    \label{fig:sigma diff_amp_off_ch1}
\end{figure}

We also check for the best fits between the Roth Grid and the \cite{Dang2025} results using the most closely matching known planet parameters using the same method as in Section \ref{sec: Roth Grid}, both with and without keeping the metallicity fixed to measured values. We find overall improved agreement, most planets consistent within 1-2 $\sigma$ versus 2-3 $\sigma$ from the measurements in this work. This is largely attributable to the large uncertainties in many of the \cite{Dang2025} measurements. For example, WASP-77A\,b has an apparently better fit with models than from POET, but only because of a $>3$x greater uncertainty. We also find that the 1600-1900 K temperature region with greater mismatches from Figure \ref{fig:sigma diff_amp_off} vanishes entirely with these data, weakening the suggestion of any statistically significant feature. 

The number of planet whose best-fit model also match the observed metallicity improves slightly (from 4 to 5 planets) but not to a degree which would influence the conclusions from the POET reductions. The best-fit model only matches the observed metallicity half the time. Again this points to the limits with the uncertainty in our data. We predict that metallicity is key to understanding the dynamics. Accounting for it should be vital to then quantifying the impact of secondary effects, yet either our phase curves or our metallicities (or more likely both) are too imprecise. A more full library of metallicity measurements, either from broad JWST wavelength coverage or high resolution spectra capturing hydrogen- and carbon-bearing species, paired with the precision of JWST or Ariel, will be vital to confirming the metallicity effect and removing its confounding influence when testing for other trends.

% A few such observations exist with JWST, but very little spectroscopic analysis of flux versus phase yet exists (exceptions: brightness temperature versus phase), none of which is compared directly to GCMs.

% One particularly noteworthy element of producing the amplitudes and offsets at 3.6 $\micron$ from the Roth Grid is the distinct shape of the amplitude versus equilibrium temperature, which we show in Figure \ref{fig:ch 1 results}. For a given set of planet parameters, the amplitude decreases (and offset increases) as temperature rises until anywhere from 1200-1600 K (depending on the model), and then increases (decreases) toward the highest temperatures. This is in line with findings by \cite{Roth2024} showing a parabolic shape to offsets in temperature and in period. However, when we compare the actual values of the fitted amplitudes and offsets between each Spitzer channel and the bolometric phase curves (also shown in Figure \ref{fig:ch 1 results}), we find temperature-dependent divergence in the results. The high amplitudes for 3.6 $\micron$ at low temperatures may be related to the presence of CH$_4$, whose absorption would lower the photospheric pressure, which has a wide feature overlapping the 3.2-3.9 $\micron$ throughput of this channel, and which would not be stable at higher temperatures. 

\subsection{RM-GCM and Cross-Model Comparison}
\label{subsec: GCM Cross-Compare}
\begin{figure}
\centering
\includegraphics[width=\columnwidth,trim={0 0 0 0},clip]{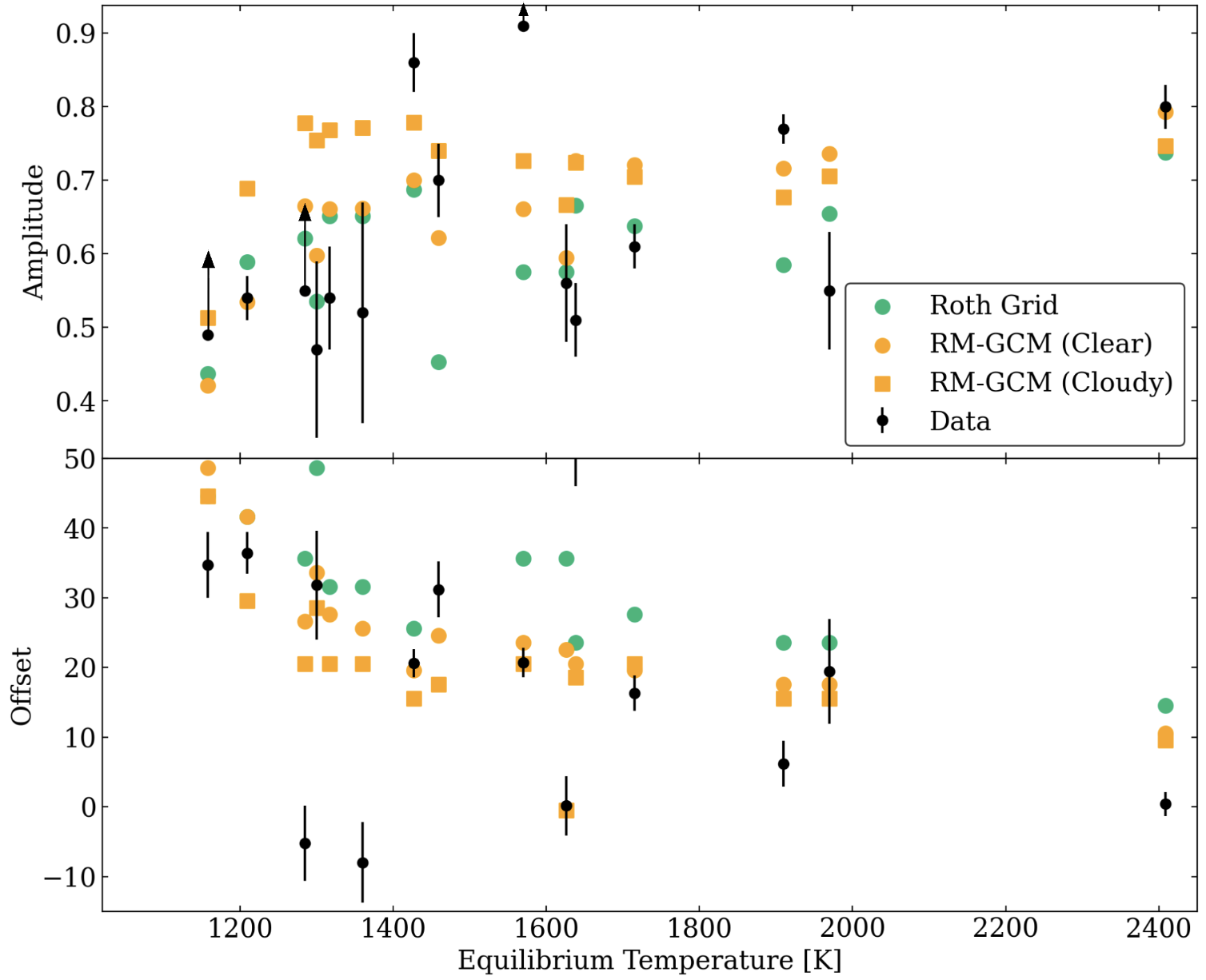}
    \caption{Comparison between RM-GCM results and the Roth Grid models which most closely match in temperature, period and metallicity (solar), plotted with the observed phase curve measurements. We see that the Roth Grid (green) predicts higher amplitudes and lower offsets in nearly all cases compared to the RM-GCM fits (orange), both in the clear (circle) and cloudy (square) cases. We note that this comparison does not include drag for either GCM, which are treated differently in each. Since most RM-GCM planets are \textless{2000} K,this is primarily impactful for WASP-121\,b (the furthest right points), for which the inclusion of magnetic drag is able to reproduce the near-zero offset seen in observations \citep{Davenport2025}.}
    \label{fig:model diff}
\end{figure}

In addition to those for the Roth Grid, we also consider simulated phase curves produced by modeling 15 of the observed hot Jupiters with the RM-GCM (see Section \ref{subsubsec: RM-GCM}). By comparing these results to the data and to the Roth Grid, we can evaluate how well simulated measurements match individual observations across different models. Our comparison of the amplitudes and offsets for the closest Roth Grid models, the RM-GCM models, and the Spitzer observations is shown in Figure \ref{fig:model diff}.

In comparing the model results, we can quantify a form of model uncertainty that accounts for three factors. First is the difference in choices for modeling the physical processes fundamental to the different GCMs. We thus compare results for clear, drag-free, solar-metallicity atmospheres that roughly match in period, equilibrium temperature, and gravity. Second is the use of a GCM grid versus bespoke models. The former requires either interpolation or comparing planets with imperfectly matching basic properties, but allows for the use of pre-existing results. The latter lets one more precisely set these properties, but incurs computational time and cost. The effect of this difference is also encapsulated in the comparison of clear, drag-free results. Third is the inclusion of additional processes that can be turned off or on when running simulations. From \cite{Parmentier2021}, \cite{Roman2021}, and \cite{Kennedy2025}, for example, we expect that clouds may effect phase curve offsets and amplitudes in ways not replicable by other physical parameters, so we also show RM-GCM results that include clouds. With JWST introducing an order of magnitude improvement in our amplitude and offset measurements \citep{Bell2024}, understanding our uncertainties across models is increasingly vital.

Here we find, in relation to the uncertainty in our observations, generally good agreement between the Roth Grid and RM-GCM results. Across the 15 planets considered, the median difference between GCMs for amplitude is 0.10, and for offsets is 11$\degree$. For these same planets, the median uncertainty range (from -1 $\sigma$ to +1 $\sigma$) in the Spitzer fits is 0.12 and 9 $\degree$, respectively. We also see model agreement across the population as a whole, most notably with the trend in decreasing offset with equilibrium temperature. In the big picture, the data appears to support this as well, signifying that even the simplest-case GCM results can broadly describe the hot Jupiter population as a whole.

The remaining challenge lies in the interrogation of individual planets. Simultaneously accounting for every known physical process would be both difficult and costly, yet we see that a number of observed planets diverge widely from model predictions, and would clearly require additional physics to describe them if the observed results prove robust. Such models do exist, although not in such large grids. \cite{Parmentier2021}, for instance, show that clouds with certain particle sizes can replicate low-offset results at low temperatures which are seen in the data but not in the GCMs considered here. For HD 149026\,b, at 1626 K, we see an almost perfect fit in offset when we model for radiatively active clouds in the RM-GCM (previous 1D models have also suggested the impact of clouds in this planet's atmosphere \citep{Mahapatra2017}). \cite{Tan2019} predict the impact of H$_2$ dissociation on phase curve observables. We have already discussed the multiple models which predict westward offsets, and adding such effects as active magnetic drag in the RM-GCM has shown to improve GCM fits for an ultra-hot Jupiter in this population (i.e., WASP-121\,b in the far right of Figure \ref{fig:model diff}); \cite{Davenport2025}).

Producing a set of models the scope of the Roth Grid while considering each of these effects is an unwieldy task. Yet even with this large population of observed thermal phase curves, the outlier planets eschew robust statistical agreement between our data and models. Larger datasets, either with eclipse mapping or partial phase curves from JWST or full phase curves from Ariel, will ideally either devalue (or correct) these results or else clearly reveal them as members of sub-populations that can then be treated separately with more complex modeling such that we need only consider such complexities in certain regions of parameter space.

\section{Conclusion}    
\label{sec:conclusion}
Observations by the Spitzer telescope have proved exceptionally valuable toward furthering our understanding of exoplanet climates, most especially through the extensive library of hot Jupiter phase curves. In this work, we present a uniform analysis of 46 Spitzer phase curves (30 newly analyzed, 16 from previous works) at 3.6 $\micron$ and 4.5 $\micron$ for 30 hot Jupiters, in the context of a large grid of GCMs.

Through empirical analysis, we support previous work by \cite{Dang2025} and \cite{Swain2025} that the scatter in the observed population obfuscates potential trends in the data that are predicted by theory. We also test predictions from theory of the impact of radius inflation by Ohmic dissipation on dynamics, finding that phase curve observations do not clearly support such predictions.

We then compare our observational results, specifically the measured phase curve amplitudes and offsets, to those post-processed at equivalent bandpasses for model planets, primarily a large SPARC/MIT GCM grid presented by \cite{Roth2024} and individual simulations run for a subset of the Spitzer planets with the RM-GCM. At 4.5 $\micron$ we find:

\begin{itemize}
    \item Broad agreement between the observed population as a whole and the simulated measurements from the Roth Grid. In the models, a wide range of potential amplitude and offset values at low temperatures taper to high-amplitude/low-offset with increasing equilibrium temperature, as radiative timescales shorten. This is also evident in the observations, with some exceptions. 
    \item There exist three groups of observed hot Jupiters which do not match with GCM predictions: lower temperature planets with near-zero or westward offsets, ultra-hot Jupiters with appreciable offsets, and planets exhibiting both large amplitudes and large offsets. The first two can potentially be explained through certain cloud prescriptions and more complex magnetic and dynamical modeling, respectively, but the third has no obvious theoretical explanation. Corroborating these results with future observations will help inform any need for novel theory.
    \item Comparison between GCMs and individual planets remains a challenge. Metallicity serves as a key driving factor for phase curve measurables in the Roth Grid, but attempting to constrain models to current metallicities from observation do not improve fits within this population.
\end{itemize}

% Additionally, although 3.6 $\micron$ observational data are scarce, the models predict a different behavior in amplitude and offset versus temperature, more reflective of predictions by theory of peaks in their values at moderate temperatures. We see also that the 4.5 $\micron$ models behave more consistently with bolometric phase curves, while 3.6 $\micron$ models diverge, especially at low temperatures, highlighting the value at obtaining phase curves at a range of different wavelengths for these planets. 

We lastly identify future efforts that may facilitate more robust comparisons between observed phase curves and GCMs:

\begin{itemize}
    \item Comparisons of multiple different GCMs across a shared parameter grid to more fully quantify the range of possible model predictions. Such comparisons would also identify which regions of parameter space are more sensitive to fine-tuning, and where certain physical processes have the most substantial effect (for those not already identified in previous work). 
    \item Predictions from GCMs of amplitude and offset versus wavelength across a range of physical processes. This would facilitate comparison with spectroscopic phase curve observations by JWST and Ariel, and identify at which wavelengths the observables should vary most greatly in comparison to observational precision. Further, interpretations of observations against expected trends in wavelength should be less sensitive to absolute differences between data and models, even for single planets.
    \item Consistent metallicity measurements (for consistent biases, done with the same instrument mode) of a population of hot Jupiters that is selected to fully cover the range of the Roth Grid (or other GCM grids) in temperature and gravity space or, alternatively, sets of metallicity measurements for planets that are as alike as feasible in radius, period, gravity, temperature, and stellar type. In either case, we can seek to better account for a parameter that models predict will substantially affect our measurements of planet dynamics.
    \item Target the planets identified in Figure \ref{fig:amp vs off other plots} with JWST to determine whether we do observe high-amplitude, high-offset planets in nature. If these results are confirmed, this will indicate a need for novel theory to describe the dynamics of at least a small subset of hot Jupiters. 
\end{itemize}

%\acknowledgements
\begin{acknowledgments}
This work was supported by NASA XRP grant 80NSSC22K0313. We thank Vivien Parmentier and Lindsey Wiser for useful conversations about interpreting the simulated phase curves.

This research has made use of the NASA Exoplanet Archive, which is operated by the California Institute of Technology, under contract with the National Aeronautics and Space Administration under the Exoplanet Exploration Program.
\end{acknowledgments}

\section*{Data Availability}
Fitted phase curves, with plots, for datasets which were newly analyzed for this work are available at \url{https://zenodo.org/records/24760798}, as are the full set of fitted amplitudes, offsets, and temperatures across the entire population.

\clearpage
\appendix
\restartappendixnumbering

\begin{figure*}[h!]
    \centering    \includegraphics[width=\textwidth]{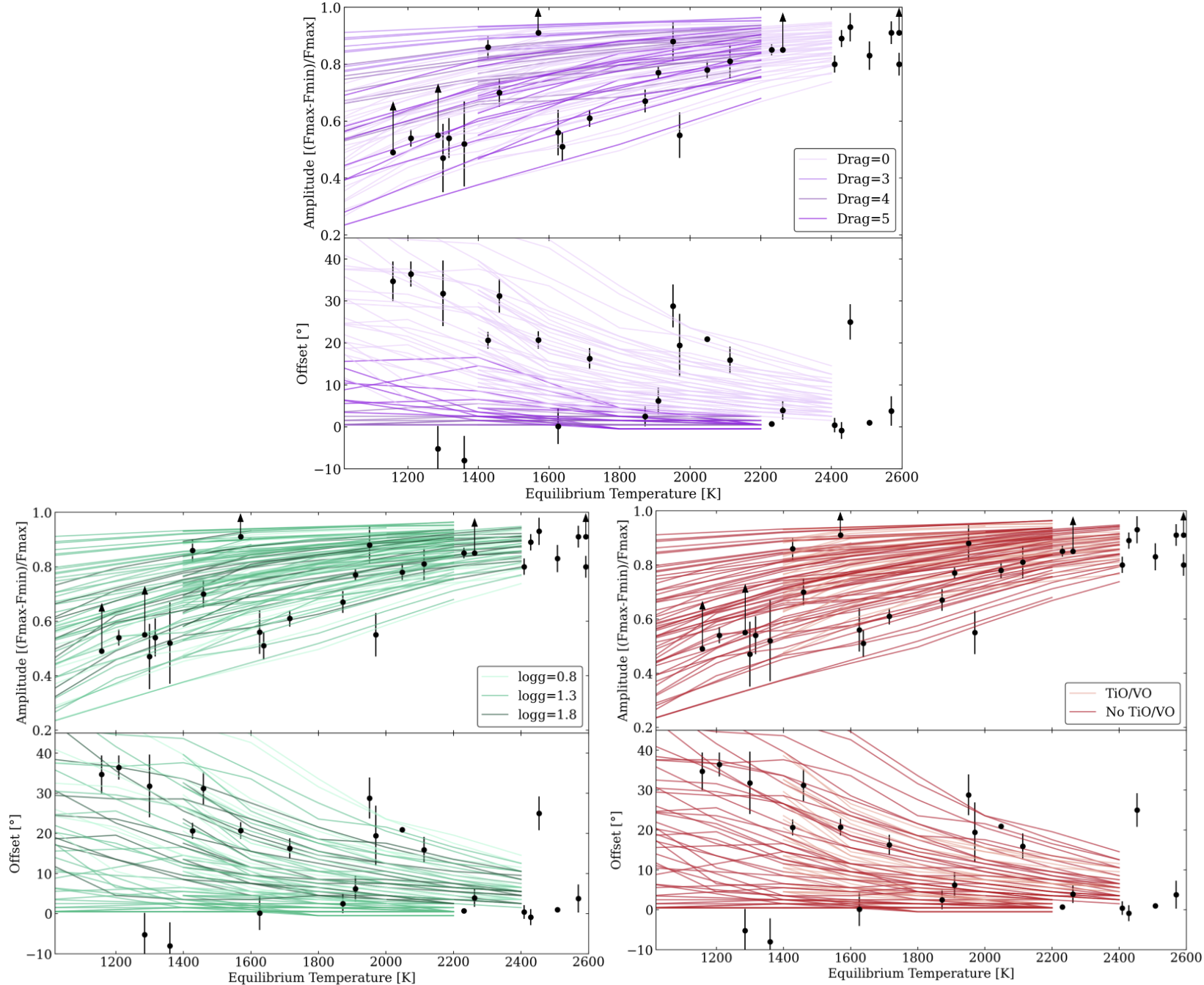}
    \caption{Similar plots to Figure \ref{fig:metallicity}, showing amplitude and offset vs temperature, now with varying drag timescales (log($\tau_{drag}$ [s])), gravity (log(g [m/s$^2$])), and the presence/absence of TiO/VO. We show that varying these parameters do not independently drive phase curve amplitudes or offsets - each value can still allow for the nearly the full range of grid results. The exception is for drag, where its inclusion allows for the potential that the bifurcated offset results in the observations can be separated into two populations: low-drag and high-drag. However, the (uniform) drag in the models is not tied to any specific physical process, and it is unclear what would generate such drag at low temperatures. \cite{Parmentier2021} provide evidence for a similar relationship using different cloud types, which serves as a compelling case for these low temperatures.}
    \label{fig:parameter plots}
\end{figure*}

\begin{figure*}[h!]
    \centering    \includegraphics[width=\textwidth]{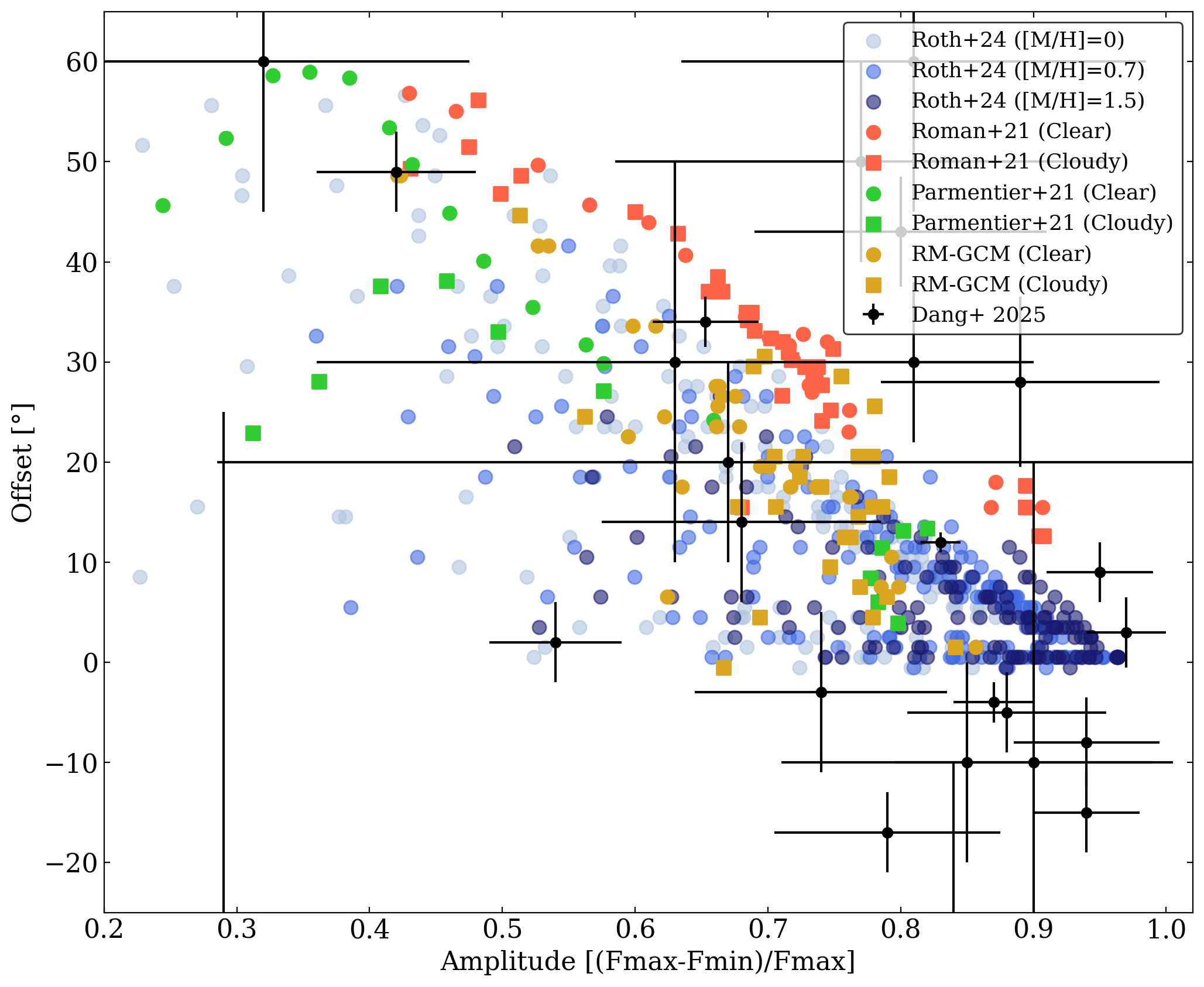}
    \caption{Recreating the the amplitude vs. offset plot from Figure \ref{fig:amp vs off}, using instead the \cite{Dang2025} reported fits. Despite generally larger uncertainties in comparison to this work and \cite{Swain2025} the populations of westward offset and high-amplitude/high-offset planets persist.}
    \label{fig:amp_off_D25}
\end{figure*}
\clearpage

% \usepackage{multirow}
% \usepackage{lscape}

\begin{table*}[]
\begin{rotatetable*}
%\centering
\hspace{-6cm}
\begin{tabular}{|l|cccc|l|cccc|l|}
\hline
\multicolumn{1}{|c|}{\multirow{3}{*}{Planet Name}} &
  \multicolumn{4}{c|}{Stellar Properties} &
  \multicolumn{1}{c|}{\multirow{3}{*}{Reference}} &
  \multicolumn{4}{c|}{Planet Properties} &
  \multicolumn{1}{c|}{\multirow{3}{*}{Reference}} \\ \cline{2-5} \cline{7-11}
\multicolumn{1}{|c|}{} &
  \multicolumn{1}{c|}{Teff} &
  \multicolumn{1}{c|}{log(g)} &
  \multicolumn{1}{c|}{{[}Fe/H{]}} &
  Radius &
  \multicolumn{1}{c|}{} &
  \multicolumn{1}{c|}{a} &
  \multicolumn{1}{c|}{i} &
  \multicolumn{1}{c|}{Radius} &
  \multicolumn{1}{c|}{Mass} &
  \multicolumn{1}{c|}{} \\ \cline{2-5} \cline{7-11}
\multicolumn{1}{|c|}{} &
  \multicolumn{1}{c|}{K} &
  \multicolumn{1}{c|}{(cm/s)\textasciicircum{}2} &
  \multicolumn{1}{c|}{(dex)} &
  Rsun &
  \multicolumn{1}{c|}{} &
  \multicolumn{1}{c|}{AU} &
  \multicolumn{1}{c|}{deg} &
  \multicolumn{1}{c|}{RJ} &
  \multicolumn{1}{c|}{MJ} &
  \multicolumn{1}{c|}{} \\ \hline
HD 189733b &
  \multicolumn{1}{c|}{5012$\pm$68} &
  \multicolumn{1}{c|}{4.57$\pm$0.02} &
  \multicolumn{1}{c|}{0.04$\pm$0.06} &
   0.783$\pm$0.014&
    \tabcite{Rosenthal2021} &
  \multicolumn{1}{c|}{0.03106$^{+.000009}_{-.000010}$} &
  \multicolumn{1}{l|}{85.69$\pm$0.10} &
  \multicolumn{1}{l|}{1.119$\pm$0.038} &
  \multicolumn{1}{l|}{1.166$\pm$0.05} &
    \tabcite{Addison2019} \\ \hline
CoRoT-2b &
  \multicolumn{1}{c|}{5625$\pm$120} &
  \multicolumn{1}{c|}{4.3$\pm$.2} &
  \multicolumn{1}{c|}{0$\pm$.1} &
   .902$\pm$.018&
    \tabcite{Ozturk2019} &
  \multicolumn{1}{c|}{.02798$\pm$.0008} &
  \multicolumn{1}{l|}{88.08$\pm$.18} &
  \multicolumn{1}{l|}{1.466$\pm$.04} &
  \multicolumn{1}{l|}{3.47$\pm$.22} &
    \tabcite{Gillon2010} \\ \hline
HD 209458b &
  \multicolumn{1}{c|}{6026$\pm$97} &
  \multicolumn{1}{c|}{4.31$\pm$.03} &
  \multicolumn{1}{c|}{-0.006$\pm$.06} &
  1.2$\pm$.02 &
   \tabcite{Rosenthal2021} &
  \multicolumn{1}{c|}{.04707$\pm$.00046} &
  \multicolumn{1}{l|}{86.71$\pm$0.05]} &
  \multicolumn{1}{l|}{1.359$\pm$.017} &
  \multicolumn{1}{l|}{0.826$\pm$.014} &
   \tabcite{Bonomo2017} \\ \hline
WASP-14b &
  \multicolumn{1}{c|}{6458$^{+141}_{-146}$} &
  \multicolumn{1}{c|}{4.31$^{+0.06}_{-0.12}$} &
  \multicolumn{1}{c|}{-0.12$\pm$.10} &
  1.326$^{+0.076}_{-0.057}$&
   \tabcite{Stassun2019} &
  \multicolumn{1}{c|}{.037$\pm$.0002} &
  \multicolumn{1}{l|}{84.32$\pm$.62} &
  \multicolumn{1}{l|}{1.38$\pm$.08} &
  \multicolumn{1}{l|}{8.840$\pm$1.400} &
    \tabcite{Stassun2017} \\ \hline
WASP-18b &
  \multicolumn{1}{c|}{6432$\pm$48} &
  \multicolumn{1}{c|}{4.310$^{+0.036}_{-0.033}$} &
  \multicolumn{1}{c|}{0.107$\pm$.080} &
   1.319$^{+0.061}_{-0.062}$&
   \tabcite{Cortes2020} &
  \multicolumn{1}{c|}{.02024$^{+.00029}_{-.00031}$} &
  \multicolumn{1}{l|}{83.5$^{+2.0}_{-1.6}$} &
  \multicolumn{1}{l|}{1.240$\pm$0.079} &
  \multicolumn{1}{l|}{10.20$\pm$0.35} &
    \tabcite{Cortes2020} \\ \hline
WASP-12b &
  \multicolumn{1}{c|}{6300$\pm$150} &
  \multicolumn{1}{c|}{4.17$\pm$.03} &
  \multicolumn{1}{c|}{.3$\pm$.1} &
  1.57$\pm$.07&
   \tabcite{Hebb2009} &
  \multicolumn{1}{c|}{.0229$\pm$.0008} &
  \multicolumn{1}{l|}{83.1$\pm$1.3} &
  \multicolumn{1}{l|}{1.79$\pm$.09} &
  \multicolumn{1}{l|}{1.41$\pm$.1} &
    \tabcite{Hebb2009} \\ \hline
WASP-19b &
  \multicolumn{1}{c|}{5616$^{+66}_{-65}$} &
  \multicolumn{1}{c|}{4.417$^{+0.020}_{-0.021}$} &
  \multicolumn{1}{c|}{.040$^{+0.250}_{-0.300}$} &
   1.064$^{+0.031}_{-0.034}$&
    \tabcite{Cortes2020} &
  \multicolumn{1}{c|}{.01652$^{+.00050}_{-.00056}$} &
  \multicolumn{1}{l|}{79.08$^{+0.34}_{-0.37}$} &
  \multicolumn{1}{l|}{1.415$^{+0.044}_{-0.048}$} &
  \multicolumn{1}{l|}{1.154$^{0.078}_{-0.080}$} &
    \tabcite{Cortes2020} \\ \hline
HAT-P-7b &
  \multicolumn{1}{c|}{6389$\pm$17} &
  \multicolumn{1}{c|}{4.07$\pm$0.06} &
  \multicolumn{1}{c|}{0.26} &
  2.00$\pm$0.28 &
   \tabcite{Stassun2017} &
  \multicolumn{1}{c|}{0.038$\pm$0.00047} &
  \multicolumn{1}{l|}{83.11$\pm$0.03} &
  \multicolumn{1}{l|}{1.51$\pm$0.21} &
  \multicolumn{1}{l|}{1.84$\pm$0.53} &
   \tabcite{Stassun2017} \\ \hline
HAT-P-23b &
  \multicolumn{1}{c|}{5905$\pm$80} &
  \multicolumn{1}{c|}{4.33$\pm$.05} &
  \multicolumn{1}{c|}{.15$\pm$.04} &
  1.203$\pm$.074&
    \tabcite{Bakos2011} &
  \multicolumn{1}{c|}{.0232$\pm$.0002} &
  \multicolumn{1}{l|}{85.1$\pm$1.5} &
  \multicolumn{1}{l|}{1.368$\pm$.09} &
  \multicolumn{1}{l|}{2.09$\pm$.111} &
    \tabcite{Bakos2011} \\ \hline
KELT-14b &
  \multicolumn{1}{c|}{5720$\pm$130} &
  \multicolumn{1}{c|}{4.166$\pm$.016} &
  \multicolumn{1}{c|}{.32$\pm$.09} &
  1.52$\pm$.03&
   \tabcite{Turner2016} &
  \multicolumn{1}{c|}{.02956$\pm$.0005} &
  \multicolumn{1}{l|}{79.67$\pm$.8} &
  \multicolumn{1}{l|}{1.52$\pm$.52} &
  \multicolumn{1}{l|}{1.196$\pm$.072} &
    \tabcite{Rodriguez2016} \\ \hline
WASP-33b &
  \multicolumn{1}{c|}{7430$\pm$100} &
  \multicolumn{1}{c|}{4.3$\pm$.2} &
  \multicolumn{1}{c|}{.1$\pm$.2} &
   1.444$\pm$.034&
    \tabcite{Collier2010} &
  \multicolumn{1}{c|}{0.0239$\pm$.00063} &
  \multicolumn{1}{l|}{86.63$\pm$0.03} &
  \multicolumn{1}{l|}{1.593$\pm$.074} &
  \multicolumn{1}{l|}{2.093$\pm$.139} &
    \tabcite{Chakrabarty2019} \\ \hline
HD 149026b &
  \multicolumn{1}{c|}{6084$^{+128}_{-151}$} &
  \multicolumn{1}{c|}{4.166$\pm$$^{+0.08}_{-0.09}$} &
  \multicolumn{1}{c|}{.33$\pm$.01} &
   1.46$^{+0.08}_{-0.06}$&
    \tabcite{Stassun2019} &
  \multicolumn{1}{c|}{.046$\pm$.0003} &
  \multicolumn{1}{l|}{84.55$\pm$0.58} &
  \multicolumn{1}{l|}{.74$\pm$.02} &
  \multicolumn{1}{l|}{.38$\pm$.06} &
    \tabcite{Stassun2017} \\ \hline
WASP-95b &
  \multicolumn{1}{c|}{5830$\pm$140} &
  \multicolumn{1}{c|}{4.36$\pm$.07} &
  \multicolumn{1}{c|}{.14$\pm$.16} &
  1.23$\pm$.09&
    \tabcite{Stassun2017} &
  \multicolumn{1}{c|}{.03416$\pm$.00083} &
  \multicolumn{1}{l|}{88.4$\pm$1.65} &
  \multicolumn{1}{l|}{1.32$\pm$.09} &
  \multicolumn{1}{l|}{1.44$\pm$.28} &
    \tabcite{Stassun2017} \\ \hline
TrES-3b &
  \multicolumn{1}{c|}{5650$\pm$75} &
  \multicolumn{1}{c|}{4.4$\pm$.1} &
  \multicolumn{1}{c|}{-.19$\pm$.08} &
  .817$\pm$.022&
    \tabcite{Sozzetti2009} &
  \multicolumn{1}{c|}{.02282$\pm$.00032} &
  \multicolumn{1}{l|}{81.99$\pm$.3} &
  \multicolumn{1}{l|}{1.32$\pm$.057} &
  \multicolumn{1}{l|}{1.91$\pm$.078} &
    \tabcite{Christiansen2011} \\ \hline
KELT-7b &
  \multicolumn{1}{c|}{6780$\pm$50} &
  \multicolumn{1}{c|}{4.149$\pm$.019} &
  \multicolumn{1}{c|}{.139$\pm$.08} &
   1.732$\pm$.04&
    \tabcite{Bieryla2015} &
  \multicolumn{1}{c|}{.04415$\pm$.0006} &
  \multicolumn{1}{l|}{83.76$\pm$.38} &
  \multicolumn{1}{l|}{1.533$\pm$.046} &
  \multicolumn{1}{l|}{1.28$\pm$.18} &
    \tabcite{Bieryla2015} \\ \hline
WASP-74b &
  \multicolumn{1}{c|}{5970$\pm$110} &
  \multicolumn{1}{c|}{4.18$\pm$.018} &
  \multicolumn{1}{c|}{.39$\pm$.13} &
   1.64$\pm$.05&
    \tabcite{Hellier2015} &
  \multicolumn{1}{c|}{.02335$\pm$.00045} &
  \multicolumn{1}{l|}{79.81$\pm$.24} &
  \multicolumn{1}{l|}{1.404$\pm$.022} &
  \multicolumn{1}{l|}{.826$\pm$.021} &
    \tabcite{Mancini2019} \\ \hline
KELT-20b &
  \multicolumn{1}{c|}{8980$\pm$100} &
  \multicolumn{1}{c|}{4.31$\pm$.02} &
  \multicolumn{1}{c|}{-.02$\pm$.07} &
   1.6$\pm$.06&
    \tabcite{Talens2018} &
  \multicolumn{1}{c|}{.052$\pm$.002} &
  \multicolumn{1}{l|}{86.12$\pm$.28} &
  \multicolumn{1}{l|}{1.741$\pm$.07} &
  \multicolumn{1}{l|}{1.28$\pm$.18} &
   \tabcite{Lund2017} \\ \hline
KELT-16b &
  \multicolumn{1}{c|}{6236$\pm$54} &
  \multicolumn{1}{c|}{4.253$\pm$.033} &
  \multicolumn{1}{c|}{-.002$\pm$.085} &
  1.36$\pm$.06&
    \tabcite{Oberst2017} &
  \multicolumn{1}{c|}{.02044$\pm$.00026} &
  \multicolumn{1}{l|}{84.4$\pm$3} &
  \multicolumn{1}{l|}{1.415$\pm$.08} &
  \multicolumn{1}{l|}{2.75$\pm$.16} &
    \tabcite{Oberst2017} \\ \hline
MASCARA-1b &
  \multicolumn{1}{c|}{7554$\pm$150} &
  \multicolumn{1}{c|}{4.0$\pm$.1} &
  \multicolumn{1}{c|}{0$\pm$.15} &
   2.1$\pm$.2&
    \tabcite{Talens2017} &
  \multicolumn{1}{c|}{.043$\pm$.005} &
  \multicolumn{1}{l|}{87$\pm$3} &
  \multicolumn{1}{l|}{1.5$\pm$.3} &
  \multicolumn{1}{l|}{3.7$\pm$.9} &
    \tabcite{Talens2017} \\ \hline
CoRoT-2b &
  \multicolumn{1}{c|}{5625$\pm$120} &
  \multicolumn{1}{c|}{4.3$\pm$.2} &
  \multicolumn{1}{c|}{0$\pm$.1} &
   .902$\pm$.018&
    \tabcite{Ozturk2019} &
  \multicolumn{1}{c|}{.0282$\pm$.002} &
  \multicolumn{1}{l|}{88.1$\pm$1} &
  \multicolumn{1}{l|}{1.414$\pm$.064} &
  \multicolumn{1}{l|}{3.31$\pm$.16} &
    \tabcite{Ozturk2019} \\ \hline
\end{tabular}
\caption{Stellar and planet parameters used for phase curves newly analyzed for this work}
\label{tab:stellar_pl parameters}
\end{rotatetable*}
\end{table*}
\clearpage

\bibliography{REFS}{}
\bibliographystyle{aasjournal}
\end{document}